\documentclass[10pt,twocolumn,a4paper]{article}

\usepackage[
    a4paper,
    top=1.55cm,
    bottom=1.75cm,
    left=1.60cm,
    right=1.60cm,
    columnsep=0.63cm
]{geometry}

\usepackage[T1]{fontenc}
\usepackage[utf8]{inputenc}
\usepackage{newtxtext,newtxmath}
\usepackage{microtype}

\usepackage{amsmath}
\usepackage{bm}

\usepackage{graphicx}
\usepackage{xcolor}
\usepackage{booktabs}
\usepackage{multirow}
\usepackage{array}
\usepackage{tabularx}
\usepackage{float}
\usepackage{placeins}
\usepackage[font=footnotesize,labelfont=bf,labelsep=period]{caption}
\usepackage[font=footnotesize]{subcaption}

\usepackage{siunitx}

\usepackage{enumitem}
\setlist{nosep,leftmargin=*}

\usepackage{titlesec}
\titleformat{\section}
  {\centering\normalfont\fontsize{10}{12}\selectfont\scshape}
  {\Roman{section}.}{0.55em}{\MakeUppercase}
\titleformat{\subsection}
  {\normalfont\fontsize{10}{12}\selectfont\itshape}
  {\Alph{subsection}.}{0.45em}{}
\titleformat{\subsubsection}
  {\normalfont\fontsize{10}{12}\selectfont\itshape}
  {\arabic{subsubsection})}{0.4em}{}
\titlespacing*{\section}{0pt}{1.6ex plus .3ex minus .2ex}{0.8ex}
\titlespacing*{\subsection}{0pt}{1.2ex plus .2ex minus .2ex}{0.4ex}
\titlespacing*{\subsubsection}{0pt}{1.0ex plus .2ex minus .2ex}{0.3ex}

\usepackage[numbers,sort&compress]{natbib}
\usepackage[
    colorlinks=true,
    linkcolor=black,
    citecolor=black,
    urlcolor=black
]{hyperref}

\makeatletter
\g@addto@macro\normalsize{%
  \setlength{\abovedisplayskip}{7pt plus 2pt minus 1.5pt}%
  \setlength{\belowdisplayskip}{7pt plus 2pt minus 1.5pt}%
  \setlength{\abovedisplayshortskip}{1pt plus 2pt}%
  \setlength{\belowdisplayshortskip}{5pt plus 1.5pt minus 1pt}%
}
\makeatother
\usepackage{balance}
\hypersetup{
    pdftitle={Rare High-Delay Events with Multi-Operator Packet Replication: An Analysis of Field Measurements on Finnish Railways},
    pdfauthor={Saeideh Mansouri and Petri M\"ah\"onen}
}

\makeatletter
\renewenvironment{abstract}{%
  \par\small
  \noindent\textbf{Abstract---}\ignorespaces
}{%
  \par\vspace{0.55em}
}
\makeatother

\graphicspath{{figures/}}

\newcommand{\RSRP}{RSRP}
\newcommand{\RSRQ}{RSRQ}

\title{\vspace{-1.0em}\fontsize{20}{23}\selectfont
Rare High-Delay Events with Multi-Operator Packet Replication: An Analysis of Field Measurements on Finnish Railways}

\author{%
\begin{tabular}{c}
\fontsize{11}{13}\selectfont
Saeideh Mansouri\thanks{Saeideh Mansouri was with the Department of Information and Communications Engineering, Aalto University, Espoo, Finland, when this research was conducted.}
\qquad\qquad Petri M\"ah\"onen\\[-0.10em]
\fontsize{9}{11}\selectfont
Department of Information and Communications Engineering, Aalto University, Espoo, Finland\\[0.15em]
\fontsize{9}{11}\selectfont
\href{mailto:saeideh.mansouri92@gmail.com}{\texttt{saeideh.mansouri92@gmail.com}}
\qquad
\href{mailto:petri.mahonen@aalto.fi}{\texttt{petri.mahonen@aalto.fi}}
\end{tabular}
}

\date{}

\begin{document}

\maketitle
\vspace{-1.0em}

\begin{abstract}
Multi-operator packet replication improves railway communication resilience, but rare high-delay events remain poorly understood. This paper analyzes 547\,020 successful delay measurements across five services in packet replication mode, together with radio measurements from 38 days of the Finnish railway measurement campaign. Only 21 delay observations (0.0038\%) meet or exceed the operational latency thresholds, all within three temporal clusters. Of the 20 observations with complete radio measurements, 18 coincide with unacceptable radio conditions across all three operators. Under such conditions, the probability of observing a delay within the highest 0.5\% of its service-specific distribution is 2.9--6.2 times the overall probability. Simultaneous unacceptable radio conditions occur 5.03--5.13 times as often as expected under statistical independence. Accounting for geographical location reduces this ratio to 1.39--2.08 and substantially weakens the observed association between serving-cell sharing and high delays. Statistical dependence between the three operators' radio conditions is stronger in the East than in the West. Under leave-one-day-out validation, pooled ROC--AUC values are 0.43--0.69 for operator-specific radio and speed features, 0.48--0.75 for combined link conditions and their recent history, and 0.70--0.90 for preceding delays. With delay history, regularized XGBoost identifies the continuation of high-delay periods more effectively than their onset. Differences in model scores across measurement days also contribute to the observed performance.
\end{abstract}


\section{Introduction}
\label{sec:introduction}

Reliable train--ground communication is a precondition for modern railway operation. In Europe, the European Rail Traffic Management System (ERTMS) and its train control component, the European Train Control System (ETCS), depend on continuous data exchange for positioning, speed supervision, and movement-authority management. The dedicated Global System for Mobile Communications--Railway (GSM-R) network that has carried this traffic is approaching obsolescence, and the successor framework, the Future Railway Mobile Communication System (FRMCS), is designed to run on modern radio technologies~\cite{indola2023}. A key strategic question is whether public 4G and 5G networks, potentially combined across multiple mobile network operators (MNOs) and other radio bearers, can support railway control traffic as an alternative to dedicated railway radio networks~\cite{mazzenga2017,delsignore2014}.

Finland's Digirail project addressed this question through a nationwide measurement campaign in which simulated ETCS traffic was transmitted over the commercial networks of all three Finnish MNOs using a multi-channel router~\cite{indola2023}. The campaign measured five network services, namely Position Report, Movement Authority (MA) Request, Transmission Control Protocol (TCP), Hypertext Transfer Protocol (HTTP), and Domain Name System (DNS). Measurements were collected in both Best Quality (BQ) and Packet Replication (PR) modes. BQ assigns each traffic flow to a single connection based on the router's dynamic link assessment, whereas PR transmits each packet simultaneously over all available radio connections and retains the first received copy~\cite{indola2023}.

In prior work~\cite{mansouri2025pimrc}, machine-learning regression models were used to reproduce the aggregate statistical characteristics of PR-mode delays and generate representative PR-mode delay data for track sections measured only in BQ mode. The previous results also showed that the vast majority of measured PR-mode delay observations remained below their corresponding predefined thresholds~\cite{indola2023,mansouri2025pimrc}.

That work, however, focused on aggregate delay behavior and did not explain the rare delay spikes that met or exceeded the service-specific operational thresholds. Understanding these residual events is important for safety-critical train control because railway communication requirements depend on high-percentile delay and reliability performance as well as median behavior~\cite{indola2023}.

This paper provides a detailed characterization of the rare high-delay events that remain under packet replication. The main contributions are summarized below.

\begin{enumerate}[leftmargin=*]

\item \textbf{Characterization of rare delay events.} The operational delay spikes are identified and examined across the five measured services, both individually and as temporal clusters.

\item \textbf{Radio conditions associated with high delay.} Rare high-delay samples are mainly associated with poor radio conditions affecting several operators at the same time. The sensitivity of this association to missing radio measurements is also examined.

\item \textbf{Analysis of multi-operator dependence and redundancy.} The independence assumption between the three operator links is examined by comparing observed simultaneous degradation with the level expected under independent radio conditions. The comparison is repeated locally to account for geographical variation in radio conditions.

\item \textbf{Spatial and regional analysis of high delays.} The spatial distribution of delay events, the East--West performance difference, serving-site density, and serving-cell sharing between Operators B and C are examined.

\item \textbf{Leakage-aware evaluation of rare-event identification.} Machine-learning models are evaluated using leave-one-day-out and temporally blocked cross-validation, with random row-level splitting as a diagnostic comparison.

\end{enumerate}

The remainder of this paper is organized as follows:
Section~\ref{sec:related} reviews the related literature. Section~\ref{sec:method} describes the measurement campaign and analysis methods. Section~\ref{sec:results} presents and discusses the measurement-based findings. Section~\ref{sec:conclusion} concludes the paper.

\section{Related Work}
\label{sec:related}

\subsection{From GSM-R to FRMCS and Public-Network Alternatives}

The transition from GSM-R to FRMCS has motivated increasing interest in the use of modern cellular technologies for railway communications. Previous studies have examined regulatory and
interoperability aspects of ERTMS~\cite{laroche2013} and the role of fifth-generation technologies in future railway communication systems~\cite{ai2020}.

Mazzenga et al.~\cite{mazzenga2017} investigated the integration of public cellular and satellite networks for future railway communications. Del Signore et al.~\cite{delsignore2014} evaluated public mobile networks for train-control and traffic-management applications, while Carro-Lagoa et al.~\cite{carrolagoa2019} used the ns-3 simulator to evaluate whether LTE could meet the quality-of-service requirements of subway applications, including communications-based train control.

The Finnish Digirail campaign extended this research through large-scale measurements over the commercial LTE networks of all three Finnish mobile network operators~\cite{indola2023}. The rare high-delay events that remain under packet replication, and the radio conditions associated with those events, have received less attention.

\subsection{Multi-Connectivity and Packet Replication}

In 5G systems, packet duplication can be implemented at the Packet Data Convergence Protocol (PDCP) layer~\cite{3gpp38323}. The PR mechanism used in the Digirail campaign follows the same general redundancy principle but operates at the multi-channel router level~\cite{indola2023}.

The benefit of multi-operator communication can be reduced when the available radio paths experience correlated degradation. Measurements from commercial mobile networks have shown that combining operators can improve availability~\cite{baltrunas2014}. Elmokashfi et al.~\cite{elmokashfi2017} found that most episodes of degraded availability were uncorrelated across operators. Infrastructure sharing can nevertheless reduce the physical independence between nominally separate operator networks~\cite{meddour2011}.

Garcia et al.~\cite{garcia2022} investigated the reliability of aggregated LTE connections along a railway line in Sweden. They reported weak correlations between the connectivity states of different operators when connectivity was defined by a reference signal received power (RSRP) above \(-115\)~dBm. In the present study, radio conditions are classified using both RSRP and reference signal received quality (RSRQ). We examine how much of the observed statistical dependence between operators is associated with geographical location and whether serving-cell sharing is associated with high delays under packet replication.

\subsection{Rare-Event, Statistical, and Spatial Analysis}

Average and median network-performance measures may not fully characterize communication reliability when a small number of high-delay events remain. For reliability-sensitive applications, tail statistics and high-percentile delay therefore provide important information in addition to measures of central tendency~\cite{dean2013tail}.

Consecutive observations can experience similar radio and propagation conditions because they are close in time and space. Treating such observations as independent can underestimate statistical uncertainty. Block bootstrap methods address this problem by resampling groups of consecutive observations, thereby preserving part of the dependence structure in the data~\cite{kunsch1989bootstrap,lahiri2003resampling}.

Spatial analysis provides a complementary view of rare network events. Density-based clustering methods such as Density-Based Spatial Clustering of Applications with Noise (DBSCAN) are suitable for this purpose because they can identify clusters without requiring the number of clusters to be specified in advance and can classify isolated observations as noise~\cite{ester1996dbscan}.

\subsection{Machine Learning for Network-Performance Prediction}

Raca et al.~\cite{raca2017} used radio key performance indicators to predict cellular throughput, showing that radio-layer information can support prediction of application-level performance. Skocaj et al.~\cite{skocaj2023} investigated latency prediction in operational 5G networks using data-driven methods including regression, anomaly detection, and forecasting.

Tree-based ensemble methods such as Random Forest and Extreme Gradient Boosting (XGBoost) are commonly used for network-performance prediction~\cite{breiman2001,chen2016}. In our earlier railway study~\cite{mansouri2025pimrc}, these methods were applied to estimate PR-mode delays. The present study investigates whether radio-state information and recent delay measurements can identify high-delay observations.

High-delay samples may occur close together in time or space, allowing random row-level splitting to place related observations from the same event in both the training and test sets. Such overlap can produce overly optimistic estimates of predictive performance~\cite{kaufman2012,kapoor2023}. Blocked and grouped cross-validation methods are more suitable for evaluating models using temporally or spatially dependent observations~\cite{roberts2017}.

\section{Measurement Campaign and Methods}
\label{sec:method}

\subsection{Digirail Measurement Campaign}

Measurements were collected over the commercial LTE networks of all three Finnish mobile network operators using a multi-channel router and three simultaneously operating cellular modems, with one modem connected to each operator. The operators are anonymized throughout this paper as Operators A, B, and C. The modems operated in LTE-only mode. Each operator assigned a priority class to the test subscription. The campaign used private access point names for test traffic~\cite{indola2023}.

The measurement campaign comprised 42 measurement sessions conducted on 38 distinct days in BQ and PR modes. The PR measurements were collected over five consecutive days from 27 June to 1 July 2022. These measurements contain approximately 39.3~h of synchronized radio data and cover about 2\,699~km of traveled track, including repeated passes.

All delay-related analyses in this study are restricted to measured PR-mode data and the corresponding radio measurements. The broader BQ dataset is used exclusively to characterize and compare radio availability, multi-operator dependence, serving-cell sharing, and serving-site density. No model-generated PR-mode delays are used.

For all five services, delay is the elapsed time from the start of a test transaction to the corresponding response. The Position Report test included a reply for timing purposes~\cite{indola2023}. Position Report, TCP, HTTP, and DNS probes were generated approximately once per second, whereas MA Requests were generated every 10~s. A delayed response can postpone the next probe, so fractions of transactions need not equal fractions of time.

\subsection{Delay Labels and Temporal Grouping}
\label{subsec:delay_labels}

Delay distributions and high-delay labels are calculated using only successful transactions with a valid delay and a recorded result code of zero. Failed transactions are reported separately because their recorded durations do not represent successful end-to-end delays.

Three delay definitions are used to distinguish operationally relevant delay spikes from the broader upper tail of the delay distribution. The first definition, denoted \texttt{op}, uses the Digirail round-trip latency targets specified at the 99\% level~\cite{indola2023} as inclusive thresholds for individual observations. A delay of at least 500~ms is classified as an operational delay spike for Position Report, MA Request, TCP, and DNS, while the corresponding threshold for HTTP is 1\,000~ms.

A second definition, denoted \texttt{soft}, applies slightly lower thresholds of 400~ms for Position Report, MA Request, TCP, and DNS, and 900~ms for HTTP. This definition is used to identify less severe high-delay observations surrounding the operational spikes.

The third definition, denoted \texttt{q995}, represents the upper 0.5\% of the successful delay distribution separately for each service. This definition accounts for differences in the normal delay range of the five services and provides a larger set of high-delay observations for statistical analysis.

For each definition, spike timestamps from all five services are combined and ordered in time. Consecutive spikes are assigned to the same temporal cluster unless the gap between them exceeds 600~s, in which case a new cluster is started. A chain of observations separated by no more than 600~s can therefore form a cluster lasting considerably longer than 600~s. Duration is the inclusive span of the recorded seconds, including gaps between observations. It does not measure service interruption time.

\subsection{Radio-State Definitions and Time Alignment}
\label{subsec:radio_state}

The radio analysis is based on RSRP and RSRQ, which are reported by all three modems. The lower bounds of the Digirail radio-performance target ranges~\cite{indola2023} are used as thresholds. In this study, an operator is classified as \emph{acceptable} when both $\mathrm{RSRP}>-100$~dBm and $\mathrm{RSRQ}>-15$~dB are satisfied. If both measurements are available and either condition is not satisfied, the operator is classified as \emph{unacceptable}. The separate poor-RSRP and poor-RSRQ indicators use values strictly below the respective thresholds. A reading exactly at a threshold therefore fails the joint criterion without triggering the corresponding poor-signal indicator.

The radio measurements are aligned with the corresponding delay measurements according to their timestamps. The radio key performance indicators (KPIs) are updated approximately every 5~s in the one-second records. Several consecutive delay observations can therefore be matched to the same modem snapshot. Each transaction start time is rounded to the nearest second and matched to the synchronized radio record. When that second is absent, a preceding record within 4~s is used only if the session and all three snapshot identifiers agree across the gap. If a delay observation cannot be reliably matched to a radio snapshot, the delay value is retained, but the associated radio variables are treated as missing and excluded from analyses that require radio information. The joint state requires valid RSRP and RSRQ for all three operators. For a poor-signal count, only reported poor readings count toward the threshold.

Position and speed are aligned separately to the nearest second. When a record is absent, we interpolate between valid satellite fixes spanning at most 40~s.

Operators A and B provide LTE signal-to-noise ratio (SNR), whereas Operator C provides signal-to-interference-plus-noise ratio (SINR). These quantities are therefore not used in the three-operator comparison. The received signal strength indicator (RSSI) is already incorporated in RSRQ. In LTE, RSRQ is defined according to 3GPP TS 36.214~\cite{3gpp36214} as
\begin{equation}
\mathrm{RSRQ}
=
\frac{N\,\mathrm{RSRP}}{\mathrm{RSSI}},
\label{eq:rsrq_definition}
\end{equation}
where \(N\) is the number of resource blocks and both powers are expressed in linear units over the same resource blocks.

Short-term changes in RSRP and RSRQ are calculated between consecutive valid modem snapshots. For operator \(i\) and radio KPI \(X\), the change associated with snapshot \(t\) is
\begin{equation}
\Delta X_i(t)
=
X_i(t)-X_i(t-1).
\label{eq:kpi_change}
\end{equation}

A sudden KPI drop is identified when \(\Delta X_i(t)\leq-10\)~dB for RSRP or \(\Delta X_i(t)\leq-5\)~dB for RSRQ.

Serving-cell transitions are inferred from changes in the serving cell reported by each modem because no signaling-level handover log is available. A transition flag is generated when the combination of carrier frequency and physical cell identifier (PCI) changes between two consecutive valid modem snapshots. The flag is associated with the later snapshot. The LTE cell identifier is not used directly to generate the transition flag because it can lag the carrier-frequency and PCI measurements by approximately one modem snapshot. The transition flag cannot distinguish among LTE handover, cell reselection, and connection re-establishment, and it does not provide the interruption duration associated with the transition.

A radio-report outage is identified when a valid modem snapshot is followed by a snapshot in which RSRP, RSRQ, and RSSI are all unavailable. Placeholder zero values produced by the modem are converted to missing values during preprocessing. Because one modem snapshot is represented by several synchronized one-second observations, the outage flag appears on the observations corresponding to the first invalid snapshot. For event-based analysis, each continuous missing-radio period therefore contributes one outage onset, assigned to the first row of its first invalid snapshot. For each operator, outage onsets separated by no more than 10~min are grouped into the same burst, while a gap longer than 10~min starts a new burst. The radio-report outage indicator represents an interruption in radio reporting and does not establish that radio coverage itself was lost.

For the spatial segment analysis, radio-report outages are expressed as onset rates per 1\,000 radio seconds. For each segment and operator, the rate is calculated as
\begin{equation}
r_{\mathrm{outage}}
=
\frac{N_{\mathrm{onset}}}
     {T_{\mathrm{radio}}}
\times 1000,
\label{eq:radio_outage_rate}
\end{equation}
where \(N_{\mathrm{onset}}\) is the number of distinct radio-report outage onsets in the segment and \(T_{\mathrm{radio}}\) is the number of observed radio seconds in that segment.

\subsection{Multi-Operator Dependence Metrics}
\label{sec:operator_dependence}

The benefit of multi-operator redundancy depends on how often poor radio conditions occur simultaneously across the three operator links. To assess this dependence, the observed frequency of simultaneous unacceptable radio states is compared with that expected under statistical independence. This analysis concerns the measured radio conditions and does not imply technical dependence between the operator networks.

Radio measurements collected in PR and BQ modes are analyzed in two datasets. The first includes PR measurements supplemented by BQ measurements in approximately 1-km spatial cells visited during PR operation. The second includes all radio measurements collected in both modes during the complete measurement campaign. The datasets overlap and do not provide independent replications.

Let \(U_i\) denote the event that Operator \(i\), where \(i\in\{A,B,C\}\), is classified as unacceptable according to the RSRP--RSRQ criterion defined earlier. For each dataset, let \(N\) denote the total number of synchronized radio seconds with valid positioning, RSRP, and RSRQ measurements for all three operators. Let \(n_i^U\) count seconds in \(U_i\) and \(n_{ABC}^U\) seconds in which all three operators are unacceptable. The marginal and observed joint fractions are
\begin{equation}
\hat p_i=n_i^U/N,\qquad
\hat P_{\mathrm{obs}}=n_{ABC}^U/N.
\label{eq:observed_joint}
\end{equation}

Under independence, the expected joint probability and the corresponding common-cause ratio (CCR) are given by
\begin{equation}
\hat P_{\mathrm{ind}}=\hat p_A\hat p_B\hat p_C,\qquad
\mathrm{CCR}=\hat P_{\mathrm{obs}}/\hat P_{\mathrm{ind}}.
\label{eq:ccr}
\end{equation}

A value of \(\mathrm{CCR}=1\) indicates that simultaneous unacceptable conditions occur at the frequency expected under independence. A value greater than one indicates that the three operators become unacceptable together more frequently than the independence assumption predicts. Agreement for this joint event alone does not establish mutual independence.

Dependence is also examined for each pair of operators. For Operators \(i\) and \(j\), let \(n_{ij}^{U}\) denote the number of observations in which both operators are simultaneously unacceptable. The pairwise dependence ratio is defined as
\begin{equation}
\mathrm{CCR}_{ij}
=
\frac{n_{ij}^{U}/N}
     {\hat{p}_i\hat{p}_j},
\qquad i\neq j.
\label{eq:pairwise_ccr}
\end{equation}

To examine how much of the observed statistical dependence is associated with geography, the independence comparison is also performed locally using square cells with side lengths of 2, 5, and 10~km. Independently of the spatial partitioning, each measurement session is divided into 10-min temporal blocks. Each valid synchronized observation is assigned to a spatial cell \(g\) and a temporal block \(b\) according to its position and timestamp, respectively. A temporal block may include observations from several spatial cells.

Let \(n_{g,b}\) denote the number of valid seconds actually observed in cell \(g\) and block \(b\). For each operator \(i\), the local unacceptable probability \(\hat{p}^{(-b)}_{i,g}\) is estimated from valid seconds observed in the same cell but in all blocks other than \(b\). The expected number of seconds with no acceptable operator in cell \(g\) and block \(b\), under local statistical independence, is
\begin{equation}
E_{g,b}
=
n_{g,b}
\prod_{i\in\{A,B,C\}}
\hat{p}^{(-b)}_{i,g}.
\label{eq:local_expected_count}
\end{equation}

Cell--block pairs are included only when the corresponding spatial cell contains at least one valid second in another block, so that the leave-one-block-out local probabilities can be estimated. The geographically conditioned expected probability is then
\begin{equation}
\hat{P}_{\mathrm{ind,local}}
=
\frac{\displaystyle\sum_{g,b} E_{g,b}}
     {\displaystyle\sum_{g,b} n_{g,b}}.
\label{eq:local_independent_joint}
\end{equation}

The observed probability is calculated over the same retained seconds, and the geographically conditioned common-cause ratio is obtained as the observed probability divided by \(\hat{P}_{\mathrm{ind,local}}\). Each cell--block contribution is weighted by its number of valid seconds. Since the retained sample can vary with spatial resolution, the unconditioned CCR is also calculated over the same retained seconds. For the local bootstrap intervals, the estimated local expectations are held fixed.

The radio-level benefit of combining the three operators is quantified using the redundancy gain,
\begin{equation}
G_{\mathrm{red}}
=
\frac{\min\{\hat{p}_A,\hat{p}_B,\hat{p}_C\}}
     {\hat{P}_{\mathrm{obs}}}.
\label{eq:redundancy_gain}
\end{equation}

The numerator in Eq.~\eqref{eq:redundancy_gain} is the probability of an unacceptable radio state for the best-performing individual operator, i.e., the operator with the lowest unacceptable fraction. The denominator is the observed probability that all three operators are simultaneously unacceptable. Thus, \(G_{\mathrm{red}}\) expresses the factor by which the multi-operator configuration reduces the unacceptable-time fraction relative to the best individual operator. The corresponding gain under statistical independence is obtained by replacing \(\hat{P}_{\mathrm{obs}}\) with \(\hat{P}_{\mathrm{ind}}\). The delay of each individual link is unavailable.

Operators B and C are classified as sharing a serving cell when both modems report the same carrier frequency and PCI during the same second. For observations with separately recorded LTE cell identifiers, this indicator is additionally validated by comparing the cell identifiers reported by the two modems. Pearson correlations between the radio measurements of Operators B and C are calculated separately for shared and non-shared observations. Radio-based sharing analyses are conducted for both datasets, whereas analyses relating sharing to delay are restricted to PR-mode measurements.

The radio-only comparison requires valid cell information for each pair. The PR transaction analysis uses a positive sharing flag only when both frequency--PCI pairs are present and identical. A missing pair on a matched snapshot leaves the flag at zero, which can misclassify sharing.

A direct comparison of shared and non-shared observations can be confounded by geography because both serving-cell sharing and poor radio conditions may be concentrated in particular parts of the route. Shared and non-shared observations are therefore compared within the same spatial cells for three outcomes. The radio outcomes are simultaneous unacceptability of all three operators and of B and C, respectively. The delay outcome is a service-specific \texttt{q995} transaction. Within each geographical cell \(i\), let \(n_{1i}\) and \(n_{0i}\) count shared and non-shared observations, \(n_i=n_{1i}+n_{0i}\), and \(a_i\) and \(c_i\) count occurrences of the outcome in those groups. Observations are synchronized seconds for radio outcomes and successful transactions for delay outcomes. The Mantel--Haenszel risk ratio~\cite{greenland1985} is
\begin{equation}
RR_{\mathrm{MH}}
=
\frac{
\displaystyle\sum_i
\frac{a_i n_{0i}}{n_i}
}{
\displaystyle\sum_i
\frac{c_i n_{1i}}{n_i}
}.
\label{eq:mh_rr}
\end{equation}

Values of \(RR_{\mathrm{MH}}>1\), \(RR_{\mathrm{MH}}\approx1\), and \(RR_{\mathrm{MH}}<1\) indicate a higher, similar, and lower outcome probability during sharing, respectively, after geographical adjustment. Only spatial cells containing both shared and non-shared observations contribute to the estimator. The geographical adjustment is repeated using 2-, 5-, and 10-km spatial cells. It does not identify the causal effect of sharing.

\subsection{Statistical Inference and Uncertainty}

Because measurements are collected continuously along the railway route, successive observations are expected to exhibit both temporal and spatial dependence, as they are often recorded at nearby locations under similar radio propagation conditions. Therefore, individual observations are not treated as statistically independent samples.

Contiguous 10-min measurement blocks are sampled with replacement to preserve short-term temporal dependence while retaining multiple blocks per session. For the statistical analyses outside the machine-learning evaluation, 2\,000 bootstrap resamples are generated, and 95\% percentile intervals are obtained from the 2.5th and 97.5th percentiles of the valid bootstrap estimates. Sensitivity to the selected block duration is additionally examined using 5-min and 30-min blocks for the main delay-tail association. These intervals describe variability across the sampled blocks and do not capture all between-day uncertainty. The main association is also examined after excluding the largest operational cluster and a 5-min margin on each side. In this case, the service-specific 99.5th percentile is recalculated from the remaining observations.

Associations between radio conditions and high-delay observations are quantified using lift. For a delay-spike definition \(S\) and a radio condition \(C\), lift is defined as
\begin{equation}
L(C)
=
\frac{P(S\mid C)}
     {P(S)}.
\label{eq:lift}
\end{equation}

Here, \(P(S)\) is the overall probability that an observation satisfies the selected delay-spike definition, whereas \(P(S\mid C)\) is the corresponding probability among observations for which condition \(C\) is present. Both probabilities use transactions for which \(C\) is defined. A lift above one indicates that high delays are more frequent under \(C\) than overall. The primary inferential analysis uses the service-specific \texttt{q995} definition because the fixed operational thresholds produce only a small number of temporal clusters.

To assess the effect of missing joint radio states, we retain the original \texttt{q995} labels for all successful transactions. Let \(n\) and \(k\) count transactions with all three operators unacceptable and the subset labeled \texttt{q995}. Let \(m_1\) and \(m_0\) count transactions with unknown joint state inside and outside the tail. With \(p\) the tail fraction among all successful transactions of that service, the extreme allocations give
\begin{equation}
L_{\min}=\frac{k}{(n+m_0)p},\qquad
L_{\max}=\frac{k+m_1}{(n+m_1)p}.
\label{eq:missing_bounds}
\end{equation}

The lower bound assigns only missing non-tail transactions to the all-unacceptable group. The upper bound assigns only missing tail transactions to it. These bounds describe sensitivity to missing states without imposing a missingness model.

For comparison with the fitted classifiers, we evaluate three individual indicators as scores for \texttt{q995}. We reverse the sign of the acceptable-operator count, the lowest available RSRP, and the lowest available RSRQ so that higher scores indicate poorer conditions.

For a separate comparison by number of acceptable operators, we report the mean delay and the fraction at or above the service-specific 99th percentile.

For the direct comparison between PR and BQ modes, radio observations are restricted to approximately 1-km spatial cells containing valid observations in both modes for each evaluated outcome. Pooled fractions weight valid synchronized seconds equally, whereas place-weighted fractions are calculated as the unweighted mean of the corresponding cell-specific proportions.

\subsection{Spatial and Regional Analysis}

The spatial distribution of high-delay observations is examined using DBSCAN~\cite{ester1996dbscan}. The geographical coordinates of high-delay observations from all five services are pooled for the analysis. Latitude and longitude are converted to radians, and geographical distance is calculated using the haversine metric. Global Navigation Satellite System (GNSS) observations with a horizontal dilution of precision (HDOP) greater than 5 are excluded before clustering. Observations for which HDOP is unavailable are retained. The DBSCAN neighborhood radius is set to 500~m, and at least two high-delay observations are required to form a hotspot. A chain of neighboring observations can therefore form a hotspot extending beyond 500~m.

A complementary segment-based analysis is performed using two spatial representations. The first divides the measurement area into approximately \(1\times1\)-km geographical grid cells. The second divides each measurement trajectory into consecutive 1-km traveled-distance segments. The grid groups repeated visits to a location, while distance segments follow individual passes. In calculating traveled distance, we discard steps implying speeds above 60~m/s to limit the effect of position jumps. A segment is classified as a high-delay segment for a given service when it contains at least one \texttt{q995} observation from that service. Each segment receives equal weight. We calculate the within-segment fraction of radio seconds with B--C sharing, mean speed including stops, and the number of distinct frequency--PCI pairs per operator. For operator-specific indicators we average the three operator differences.

The boundary at \(25.7^{\circ}\mathrm{E}\) is the rounded median longitude of the PR radio observations. We classify positions east of this boundary as East and all others as West in both modes. Within each region and radio dataset, we recompute marginal and joint fractions, the three-operator and B--C ratios, and the gain relative to the best operator in that region. These pooled regional ratios are unconditioned. East minus West differences are computed in each joint block resample, with the same multiplicity on both sides for blocks crossing the boundary. We compare mean PR delays by region both for all successful transactions and for those with at least one acceptable operator.

Serving-site density is estimated from the LTE cell identifiers recorded by the modems together with the GNSS trajectory. The traveled distance within each measurement session is divided into balanced segments of approximately 10~km, with an allowable length range of 8--12~km to minimize the discarded distance. The same segment boundaries are used for all three operators. For each uninterrupted sequence with the same carrier frequency and PCI within a session, we take the most frequent valid LTE cell identifier and divide it by 256, retaining the integer part as a site identifier. We count distinct identifiers for each operator, excluding segments without a valid identifier for that operator. The average number of distinct serving sites per segment is calculated separately for the East and West for both datasets defined in Section~\ref{sec:operator_dependence}. Since this procedure identifies only the observed serving sites, the resulting estimates do not represent the total density of deployed network infrastructure.

\subsection{Leakage-Aware Machine-Learning Evaluation}
\label{subsec:ml_methodology}

Machine-learning models are used to assess whether radio-state information and recent delay measurements can identify rare high-delay observations at the current measurement time. Separate binary classifiers are evaluated for Position Report, MA Request, TCP, HTTP, and DNS using successful transactions with valid end-to-end delay measurements.

\subsubsection{Classification Target}

The classification target, \texttt{q995}, identifies the highest 0.5\% of successful delays for each service, as introduced in Section~\ref{subsec:delay_labels}. The binary label is
\begin{equation}
 y_i^{\mathrm{q995}}=\mathbb{I}\!\left[D_i\geq Q_{0.995}(D)\right],
 \label{eq:ml_q995}
\end{equation}
where $D_i$ is the measured end-to-end delay of observation $i$, $Q_p(\cdot)$ denotes the $p$-quantile, and $\mathbb{I}(\cdot)$ is an indicator function. The threshold is calculated separately for each service from its successful measurements across all five PR days, including the held-out day. This fixed retrospective definition allows a common threshold across folds. The current delay is never a feature.

\subsubsection{Feature Representations}

\emph{1) Operator-oriented radio features.} The 45-feature representation contains 12 radio-level features, 20 radio-change features, and 13 speed-related features. The radio-level features comprise the RSRP and RSRQ classes for each of the three operators, along with six indicators denoting whether at least one, at least two, or all three operators have poor RSRP or poor RSRQ. The change features comprise, for each operator, the RSRP and RSRQ differences between successive valid modem snapshots, two corresponding degradation flags, an inferred serving-cell-transition indicator, and a carrier-frequency-change indicator. Two additional flags record whether one or more, or at least two, operators undergo an inferred serving-cell transition.

For the four ordered levels of each metric, the top two classes start at \(-90\) and \(-100\)~dBm for RSRP, and \(-10\) and \(-15\)~dB for RSRQ. The lowest class includes values at or below \(-110\)~dBm and \(-20\)~dB, respectively. Intermediate values below the second class form the third class. Missing readings receive a separate code.

For speed \(v_i\), operator \(o\), and \(X\in\{\mathrm{RSRP},\mathrm{RSRQ}\}\), the magnitude of an adverse change is \(d^X_{o,i}=\max(0,-\Delta X_{o,i})\). Speed and the following 12 interactions form the third group.
\begin{align}
 f^{X,\mathrm{speed}}_{o,i}&=v_i d^X_{o,i},\\
 f^{X,\mathrm{high}}_{o,i}&=
 \mathbb{I}\!\left[v_i\geq Q_{0.75}(v)\right]d^X_{o,i}.
 \label{eq:ml_speed_interactions}
\end{align}

The first interaction weights radio degradation by train speed, whereas the second retains the degradation magnitude only at speeds at or above the 75th-percentile threshold. For each service, the speed threshold is estimated across the five PR days, and its sensitivity to estimation using only the training days of each leave-one-day-out (LODO) fold is examined.

\emph{2) Replicated-link and temporal-context features.} This representation comprises 18 instantaneous link-state features and 23 temporal-context features. The instantaneous features include the number of acceptable operators, based on the RSRP--RSRQ criteria defined in Section~\ref{subsec:radio_state}, and the number of distinct acceptable serving-cell paths. The latter accounts for serving-cell sharing between Operators B and C and is calculated as
\begin{equation}
\begin{aligned}
n_i^{\mathrm{net}}={}&a_{A,i}
+\sigma_i^{BC}\max(a_{B,i},a_{C,i})\\
&+(1-\sigma_i^{BC})(a_{B,i}+a_{C,i}),
\end{aligned}
\label{eq:ml_independent_networks}
\end{equation}
where $a_{o,i}$ indicates whether operator $o$ satisfies the previously defined acceptability criteria, and $\sigma_i^{BC}$ indicates serving-cell sharing between Operators B and C. When sharing is observed, these two operators contribute at most one distinct acceptable serving-cell path. The remaining instantaneous features are the sharing flag, the individual and ordered RSRP and RSRQ values, the number of operators with valid readings, and counts with poor RSRP and poor RSRQ.

Temporal-context features are calculated separately within each measurement session using trailing windows of $w\in\{30,120\}$~s, including the current observation. Each contributes the minimum and mean of the best RSRP, best RSRQ, and acceptable-operator count, the minimum distinct-path count, sums of transition and outage flags, and the B--C sharing fraction. The remaining features are time since the last transition (capped at 600~s and undefined before the first transition) and changes in best RSRP and RSRQ from the earliest available readings in the 30-s window.

\emph{3) Preceding-delay features.} Three features describe the same service's recent end-to-end delay. They are defined as
\begin{equation}
\begin{aligned}
 h_i^{\mathrm{last}}&=D_{i-1},\\
 h_i^{\mathrm{max5}}&=\max_{1\leq k\leq\min(5,m_i)}D_{i-k},\\
 h_i^{\mathrm{mean30}}&=
 \frac{1}{\min(30,m_i)}
 \sum_{k=1}^{\min(30,m_i)}D_{i-k},
\end{aligned}
\label{eq:ml_delay_history}
\end{equation}
where $m_i$ is the number of preceding valid observations of that service in the same session. The statistics use the available history when fewer than five or 30 earlier observations exist and remain undefined when no preceding observation is available. The three features are evaluated alone and together with the 41 link-and-context features, yielding a 44-feature combined representation.

\subsubsection{Classification Models}

Four classification models are evaluated, namely XGBoost, regularized XGBoost, random forest (RF), and $L_2$-regularized logistic regression (LR). The original XGBoost configuration uses 300 trees, a maximum depth of three, a learning rate of 0.03, row and column subsampling of 0.8, a binary log-loss objective, and a positive-class weight equal to the negative-to-positive ratio in the training set.

The regularized XGBoost configuration uses 200 trees, a maximum depth of 2, a learning rate of 0.05, row and column subsampling of 0.7, an $L_2$ penalty of $\lambda=10$, and no positive-class reweighting. Its minimum child weight is set to 20 when the training fold contains at least 200 positive observations, and to 2 otherwise.

The RF consists of 500 trees, with a maximum depth of five, a minimum of two observations per leaf, and balanced class weights. LR uses $L_2$ regularization with $C=0.1$, balanced class weights, and a maximum of 3\,000 iterations.

XGBoost handles missing feature values natively. For RF and LR, missing values are replaced using median imputation with additional missingness indicators. LR additionally applies feature standardization. The imputation and standardization parameters are estimated from the training data and applied unchanged to the held-out observations. We use scores for ranking without assuming probability calibration.

\subsubsection{Cross-Validation and Discrimination Metrics}

LODO cross-validation is used as the primary evaluation procedure. In each fold, models are trained using four days and evaluated on the remaining day. Since the measurement days also differ in geographical coverage, LODO evaluates generalization across days and their associated radio and operating conditions. The geographical coverage and the distribution of high-delay observations across the five measurement days are examined separately.

Two additional validation procedures are used to assess the sensitivity of model performance to temporal dependence and train--test partitioning.

\begin{figure}[t]
    \centering
    \includegraphics[width=\columnwidth]
    {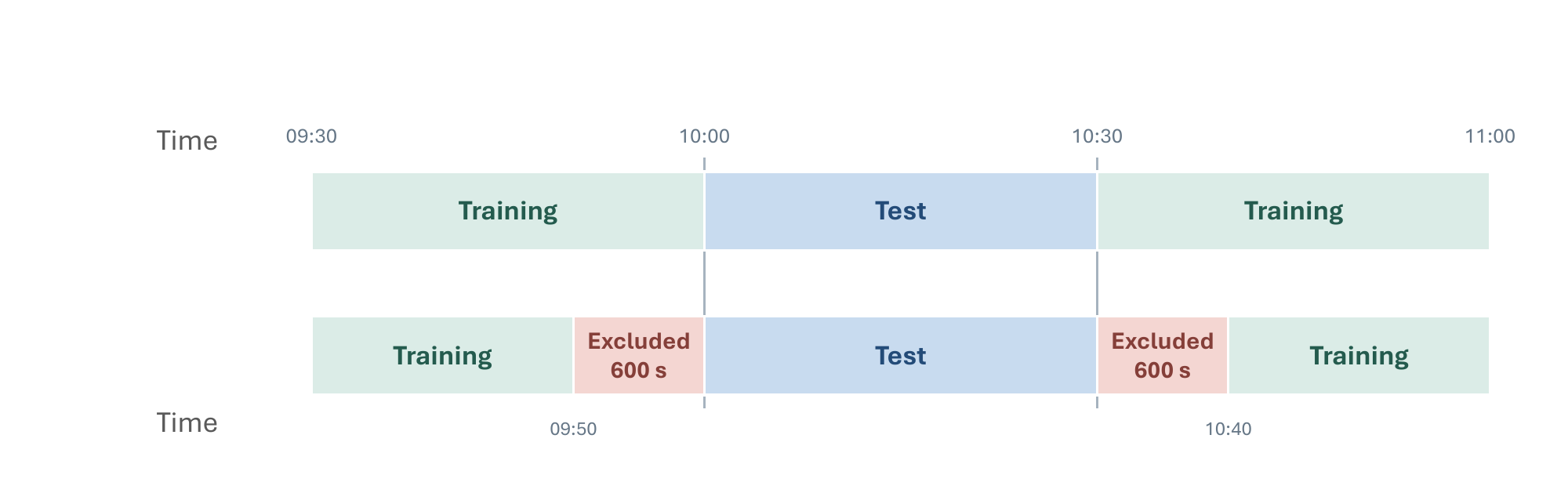}
    \caption{30-min cross-validation blocks with
    10-min training exclusion.}
    \label{fig:blocked_cv}
\end{figure}

First, five-fold blocked cross-validation divides each measurement session into consecutive 30-min blocks. These blocks are randomly assigned to five folds. To reduce temporal dependence near block boundaries, training observations within 600~s of any test observation in the same session are excluded (Fig.~\ref{fig:blocked_cv}). The 30-min blocks allow longer contiguous test intervals than the exclusion margin. The five-fold procedure is repeated using three different random block assignments (seeds 42, 0, and 1). The resulting ROC--AUC values are summarized by their mean and range.

Second, a stratified random 70/30 train--test split (seed 42) is included as a diagnostic comparison.

The primary metric is the area under the receiver operating characteristic curve (ROC--AUC), which measures the ability to rank positive observations above negative ones independently of a fixed decision threshold. For LODO evaluation, the classification scores from all five held-out days are pooled to calculate the overall ROC--AUC. For the pooled ROC--AUC, statistical uncertainty is estimated using 200 bootstrap resamples of 10-min blocks defined within measurement sessions. The 2.5th and 97.5th percentiles of the resulting distribution define the 95\% confidence interval. These intervals condition on the fitted models.

Given the low prevalence of positive observations, average precision (AP) is also reported to characterize precision--recall performance. AP lift is defined as
\begin{equation}
L_{\mathrm{AP}} =
\frac{\mathrm{AP}}{\pi},
\qquad
\pi=\frac{N_{+}}{N},
\label{eq:ml_ap_lift}
\end{equation}
where $N_{+}$ and $N$ are the numbers of positive and total observations for the evaluated service and target, respectively. An AP lift of one corresponds to the positive-class prevalence reference.

Since pooled ROC--AUC can be influenced by differences in score distributions between measurement days, discrimination is also evaluated separately for each held-out day. To further examine the influence of day-level score differences, classification scores are converted into within-day percentile ranks as follows.
\begin{equation}
\widetilde{s}_i =
\frac{
\operatorname{rank}_{d(i)}(\hat{s}_i)
}{
N_{d(i)}
},
\label{eq:ml_within_day_rank}
\end{equation}
where $\hat{s}_i$ is the classification score of observation $i$, $\operatorname{rank}_{d(i)}(\hat{s}_i)$ is its rank among scores from the same measurement day, with ties assigned their average rank, and $N_{d(i)}$ is the number of scored observations on that day. This transformation is applied only during retrospective evaluation and is not used for model training.

\subsubsection{Onset Assessment}

Positive observations are categorized as onsets when no earlier positive observation of the same service and session occurred during the preceding 60~s. Other positive observations are continuations. Onset and continuation ROC--AUC values are calculated separately against negative observations to distinguish the identification of new high-delay occurrences from recognition of ongoing elevated-delay periods.

\begin{table*}[!tp]
\centering
\caption{PR transaction counts, successful-delay statistics,
and high-delay observations.}
\label{tab:delay_summary}
\small
\setlength{\tabcolsep}{6pt}
\begin{tabular}{lrrrrrrrrr}
\hline
Service & Successful & Failed & Median & p99 & p99.5 & Max.
& \texttt{op} & \texttt{soft} & \texttt{q995}\\
& & & (ms) & (ms) & (ms) & (ms) & & & \\
\hline
Position Report & 133\,352 & 0 & 65.8 & 95.9 & 101.8 & 5\,787 & 5 & 8 & 667\\
MA Request & 14\,043 & 0 & 88.2 & 120.7 & 126.8 & 6\,558 & 2 & 3 & 71\\
TCP & 128\,926 & 3\,348 & 35.9 & 59.8 & 63.1 & 1\,901 & 5 & 8 & 645\\
HTTP & 132\,937 & 0 & 79.7 & 115.0 & 119.6 & 31\,569 & 5 & 5 & 665\\
DNS & 137\,762 & 2 & 41.9 & 66.5 & 69.9 & 10\,071 & 4 & 6 & 689\\
\hline
Total & 547\,020 & 3\,350 & -- & -- & -- & -- & 21 & 30 & 2\,737\\
\hline
\end{tabular}
\end{table*}

\begin{table*}[!tp]
\centering
\caption{Temporal clusters identified using the \texttt{soft}
delay definition.}
\label{tab:delay_clusters}
\small
\setlength{\tabcolsep}{6pt}
\begin{tabular}{lcccccc}
\hline
Cluster &
Start time (UTC) &
Duration (s) &
Services with \texttt{soft} delays &
\texttt{op} &
\texttt{soft} &
Maximum delay (ms) \\
\hline
E1 & 27 Jun., 12:10:44 & 1   & DNS                          & 0  & 1  & 409 \\
E2 & 27 Jun., 13:25:45 & 2   & DNS, HTTP, Position, TCP     & 4  & 4  & 2\,195 \\
E3 & 29 Jun., 08:40:21 & 171 & DNS, HTTP, MA                & 5  & 5  & 31\,569 \\
E4 & 29 Jun., 14:10:03 & 216 & DNS, HTTP, MA, Position, TCP & 12 & 19 & 8\,940 \\
E5 & 1 Jul., 05:49:02  & 1   & TCP                          & 0  & 1  & 428 \\
\hline
\end{tabular}
\end{table*}

\section{Results}
\label{sec:results}

\subsection{Delay Performance and Rare Operational Delay Spikes}
\label{subsec:delay_results}

After excluding 3\,348 unsuccessful TCP transactions and two unsuccessful DNS transactions, the PR measurements contain 547\,020 successful delay observations across the five services. Only 21 observations meet or exceed the operational latency thresholds, corresponding to 0.0038\% of the successful measurements.

Table~\ref{tab:delay_summary} summarizes the delay distributions and the three high-delay definitions introduced in Section~\ref{subsec:delay_labels}. Median delay ranges from 35.9~ms for TCP to 88.2~ms for MA Request. The 99.5th percentile ranges from 63.1~ms for TCP to 126.8~ms for MA Request and remains well below the corresponding operational threshold for every service.

The \texttt{soft} thresholds identify 30 high-delay observations distributed across five temporal clusters (Table~\ref{tab:delay_clusters}). All 21 operational-threshold delay spikes occur in E2, E3, and E4. E3 lasts approximately 171~s and contains five operational-threshold spikes, including the maximum observed HTTP delay of 31.6~s. E4 is the largest cluster, lasting approximately 216~s and containing 12 of the 21 operational-threshold spikes and 19 of the 30 \texttt{soft} observations. All five services are represented in E4, although MA Request crosses only the \texttt{soft} threshold in this cluster. Consequently, the number of individual high-delay observations does not represent the number of distinct events.

\subsection{Radio Conditions During High-Delay Observations}
\label{subsec:radio_tail}

Operational delay spikes are strongly concentrated in periods of simultaneous radio degradation across the operator links. Complete radio measurements were available for 20 of the 21 operational spikes and 26 of the 30 \texttt{soft} observations (Table~\ref{tab:radio_state_spikes}). One MA Request spike in E3 lacked a complete joint radio state. Of the 20 operational delay spikes with complete radio measurements, 18 occur when all three operators are unacceptable, and all 20 occur when at least two operators are unacceptable.

\begin{table}[!htbp]
\centering
\caption{Radio conditions at \texttt{op} and \texttt{soft} spikes. The first three rows require complete measurements from all three operators. Other indicators use the available reports.}
\label{tab:radio_state_spikes}
\footnotesize
\setlength{\tabcolsep}{4pt}
\begin{tabular}{lcc}
\hline
Condition & \texttt{op} & \texttt{soft} \\
\hline
All three operators unacceptable      & 18/20 & 23/26 \\
At least two operators unacceptable   & 20/20 & 25/26 \\
All three operators acceptable        & 0/20  & 1/26  \\
Any poor RSRQ                         & 19/21 & 26/30 \\
At least two operators with poor RSRQ & 14/21 & 21/30 \\
All three operators with poor RSRQ    & 5/21  & 10/30 \\
First missing snapshot, any operator            & 0/21  & 3/30  \\
B--C serving-cell sharing             & 13/21 & 14/30 \\
Inferred serving-cell transition      & 10/21 & 17/30 \\
\hline
\end{tabular}
\end{table}

Table~\ref{tab:q995_lift} reports the lift of the service-specific upper 0.5\% delay tail under selected radio conditions. A consistent association is observed when all three operators are unacceptable. Among observations with a known joint radio state, the lift under this condition ranges from 2.9 for Position Report to 6.2 for HTTP. The 95\% block-bootstrap intervals remain above one for all five services. Poor RSRP or poor RSRQ on at least two operators also shows a consistent positive association.

\begin{table*}[!tp]
\centering
\caption{Lift of the \texttt{q995} delay tail under selected radio
conditions. Values are lift [95\% block-bootstrap interval].}
\label{tab:q995_lift}
\resizebox{\textwidth}{!}{
\begin{tabular}{lccccc}
\hline
Condition &
Position Report &
MA Request &
TCP &
HTTP &
DNS \\
\hline

All three operators unacceptable
& 2.9 [1.6, 4.0]
& 3.7 [1.4, 5.8]
& 3.2 [1.8, 4.8]
& 6.2 [3.8, 8.5]
& 3.4 [1.9, 4.9] \\

At least two operators unacceptable
& 2.2 [1.5, 2.8]
& 2.3 [1.4, 3.2]
& 2.7 [1.9, 3.3]
& 3.4 [2.6, 4.0]
& 2.2 [1.6, 2.7] \\

At least two operators with poor RSRQ
& 4.1 [1.6, 5.8]
& 3.5 [1.2, 6.3]
& 4.7 [1.9, 6.6]
& 5.4 [2.1, 7.6]
& 3.4 [1.7, 4.8] \\

At least two operators with poor RSRP
& 2.9 [1.9, 4.1]
& 3.2 [2.0, 4.6]
& 4.4 [3.0, 5.6]
& 5.5 [3.9, 7.1]
& 3.4 [2.3, 4.4] \\

All three operators with poor RSRP
& 2.4 [1.4, 3.7]
& 3.8 [1.5, 6.5]
& 4.3 [2.3, 7.0]
& 8.1 [4.3, 12.8]
& 4.2 [2.2, 6.5] \\

First missing snapshot, any operator
& 15.2 [7.4, 26.9]
& 13.9 [0.0, 48.4]
& 21.5 [8.2, 36.2]
& 13.7 [2.7, 32.6]
& 14.6 [4.4, 28.8] \\

B--C serving-cell sharing
& 1.3 [1.0, 1.8]
& 1.5 [1.1, 2.0]
& 1.7 [1.4, 2.2]
& 1.6 [1.3, 2.0]
& 1.9 [1.6, 2.2] \\

Inferred serving-cell transition
& 0.7 [0.5, 1.0]
& 0.9 [0.4, 1.4]
& 0.8 [0.6, 1.1]
& 1.2 [0.9, 1.5]
& 0.8 [0.6, 1.0] \\

RSRP drop, any operator
& 0.7 [0.4, 1.0]
& 0.2 [0.0, 0.6]
& 0.6 [0.4, 0.9]
& 0.8 [0.6, 1.2]
& 0.9 [0.6, 1.2] \\

\hline
\end{tabular}}
\end{table*}

The joint radio state was unknown for 6\,367 of 547\,020 successful transactions (1.16\%) and 306 of 2\,737 \texttt{q995} observations (11.18\%). This difference motivates the sensitivity analysis in Table~\ref{tab:missing_radio}. Even the lower bound in Eq.~\eqref{eq:missing_bounds} exceeded one for every service. The estimated magnitude remained sensitive to missing states, particularly for MA Request.

Excluding E4, the largest operational temporal cluster, together with a 5-min margin on each side, leaves the lift above one for all five services. Repeating the block-bootstrap analysis using 5-min and 30-min blocks instead of the primary 10-min blocks also gives the same qualitative conclusion.

\begin{table}[!htbp]
\centering
\caption{Transactions with unknown joint radio state and sensitivity of \texttt{q995} lift when all three operators are unacceptable. Bounds are extreme allocations, separate from bootstrap intervals.}
\label{tab:missing_radio}
\footnotesize
\setlength{\tabcolsep}{3pt}
\begin{tabular*}{\columnwidth}{@{\extracolsep{\fill}}lrrrr@{}}
\toprule
& \multicolumn{2}{c}{Unknown state} & \multicolumn{2}{c}{Lift bounds}\\
\cmidrule(lr){2-3}\cmidrule(l){4-5}
Service & All & \texttt{q995} & Lower & Upper\\
\midrule
Position & 1\,545 & 123 & 1.89 & 6.41\\
MA & 173 & 15 & 2.32 & 7.61\\
TCP & 1\,465 & 74 & 2.27 & 5.52\\
HTTP & 1\,552 & 56 & 4.58 & 7.58\\
DNS & 1\,632 & 38 & 2.59 & 4.47\\
\midrule
Total & 6\,367 & 306 & -- & --\\
\bottomrule
\end{tabular*}
\end{table}

Observations matched to the first missing radio snapshot produce the largest point-estimate lift values, ranging from 13.7 to 21.5 across the five services. However, these events are rare and the corresponding uncertainty intervals are wide. In particular, only one MA Request \texttt{q995} observation coincides with the first missing snapshot of a radio-report outage, resulting in an interval that includes zero. Reporting gaps alone cannot establish loss of coverage.

Inferred serving-cell transitions and RSRP drops showed no consistent positive association with the delay tail. The approximately 5-s update interval limits the ability to resolve shorter changes.

B--C serving-cell sharing shows a modest unadjusted association with the upper delay tail, with lift values ranging from 1.3 to 1.9. Because serving-cell sharing is geographically concentrated, this relationship is examined further using the location-adjusted analysis in Section~\ref{subsec:network_sharing}.

The individual radio-state features nevertheless provide limited discrimination of high-delay observations. The number of acceptable operators gives single-feature ROC--AUC values between 0.61 and 0.71, while the worst-operator RSRP gives values between 0.53 and 0.69 and the worst-operator RSRQ between 0.49 and 0.63 (Table~\ref{tab:single_radio_auc}).

\begin{table}[!htbp]
\centering
\caption{Single-indicator ROC--AUC for \texttt{q995} in PR mode. Lower values of each indicator imply a higher score.}
\label{tab:single_radio_auc}
\footnotesize
\setlength{\tabcolsep}{2.4pt}
\begin{tabular*}{\columnwidth}{@{\extracolsep{\fill}}lccc@{}}
\toprule
Service & \shortstack{Acceptable\\operators} & \shortstack{Worst\\RSRP} & \shortstack{Worst\\RSRQ}\\
\midrule
Position & 0.61 & 0.56 & 0.49\\
MA & 0.62 & 0.53 & 0.49\\
TCP & 0.61 & 0.60 & 0.53\\
HTTP & 0.71 & 0.69 & 0.63\\
DNS & 0.61 & 0.61 & 0.58\\
\bottomrule
\end{tabular*}
\end{table}

\subsection{Spatial Distribution of High-Delay Observations}
\label{subsec:spatial_results}

All \texttt{op} observations belong to the \texttt{soft} set, which in turn lies within \texttt{q995}. DBSCAN identifies the same four hotspots under the two fixed thresholds (Table~\ref{tab:spatial_summary}). One DBSCAN hotspot corresponds to temporal cluster E2, one to E3, and two to E4. Thus, E4 forms one temporal cluster but extends across two DBSCAN hotspots as the train moves along the route.

\begin{table}[!htbp]
\centering
\caption{Temporal and spatial grouping by delay label. Only spatial grouping requires valid positions. Of the 247 \texttt{q995} hotspots, 34 span two temporal clusters, including 29 with observations on different days.}
\label{tab:spatial_summary}
\scriptsize
\setlength{\tabcolsep}{2.5pt}
\begin{tabular}{lccccc}
\hline
Label &
\shortstack{Valid\\position} &
\shortstack{Temporal\\clusters} &
\shortstack{DBSCAN\\hotspots} &
\shortstack{Within\\hotspots} &
Noise \\
\hline
\texttt{op}   & 21      & 3  & 4   & 18     & 3   \\
\texttt{soft} & 30      & 5  & 4   & 25     & 5   \\
\texttt{q995} & 2\,735  & 43 & 247 & 2\,476 & 259 \\
\hline
\end{tabular}
\end{table}

Under the same 600-s temporal grouping rule, the 2\,737 \texttt{q995} observations form 43 temporal clusters. Of these observations, 2\,735 have usable position information. DBSCAN identifies 247 hotspots containing 2\,476 observations, while 259 observations are classified as DBSCAN noise. Of the 247 \texttt{q995} DBSCAN hotspots, 213 are each associated with only one temporal cluster. The remaining 34 DBSCAN hotspots are associated with two different temporal clusters, indicating that high-delay observations reappear at the same locations. For 29 of these hotspots, the two temporal clusters fall on different measurement days. The longest chains of high delays span several hours, so a temporal cluster need not indicate a continuous episode of poor service.

The largest \texttt{q995} DBSCAN hotspot contains 517 observations and has a straight-line extent of approximately 5.4~km, which is possible because DBSCAN can connect chains of neighboring observations. Within this hotspot, nearly half the high-delay transactions coincided with a missing report from Operator B or C. All eight onsets for B form a single burst during the 28-min hotspot window (Table~\ref{tab:outage_concentration}). This concentration limits generalization of the outage association across the route.

\begin{table}[!htbp]
\centering
\caption{PR radio-report outages. The last column counts missing radio seconds during the largest \texttt{q995} hotspot (29 June, 08:41--09:09 UTC). In this hotspot (5.4~km straight-line extent), 247 of 517 tail transactions lacked a report from B or C.}
\label{tab:outage_concentration}
\footnotesize
\setlength{\tabcolsep}{2.4pt}
\begin{tabular*}{\columnwidth}{@{\extracolsep{\fill}}lrrrr@{}}
\toprule
Operator & Onsets & Bursts & \shortstack{Missing\\seconds} & \shortstack{Seconds in\\window}\\
\midrule
A & 1 & 1 & 4 & 0\\
B & 8 & 1 & 590 & 590\\
C & 19 & 16 & 1\,025 & 614\\
\bottomrule
\end{tabular*}
\end{table}

Table~\ref{tab:spatial_radio} compares radio conditions between segments containing at least one service-specific \texttt{q995} observation and the remaining measured segments under both spatial representations. For each service and radio indicator, the value in the remaining measured segments is subtracted from the corresponding value in the \texttt{q995} segments. For all five services and under both spatial representations, poor RSRP is more frequent in segments containing at least one service-specific \texttt{q995} observation. Poor RSRQ shows a smaller and less consistent difference. Inferred serving-cell transitions and RSRP drops are less frequent in these segments. Cell diversity varies little across route-distance segments.

\begin{table*}[!tp]
\centering
\caption{Mean differences between segments with and without \texttt{q995} observations, averaged across operators. Positive values indicate higher values in segments with high delay. Percentage-point differences are denoted by pp.}
\label{tab:spatial_radio}
\scriptsize
\setlength{\tabcolsep}{5pt}
\begin{tabular}{llccccc}
\hline
Indicator & Representation & Position & MA & TCP & HTTP & DNS \\
\hline
Poor RSRP (pp)
& 1-km grid
& $+7.377$ & $+12.404$ & $+10.122$ & $+14.885$ & $+9.460$ \\
& 1-km route
& $+5.672$ & $+9.735$ & $+9.470$ & $+14.941$ & $+8.777$ \\

Poor RSRQ (pp)
& 1-km grid
& $+0.191$ & $+3.384$ & $+0.582$ & $+1.368$ & $+0.167$ \\
& 1-km route
& $-0.754$ & $+5.537$ & $+0.467$ & $+0.845$ & $+0.392$ \\

Inferred serving-cell transition (pp)
& 1-km grid
& $-3.112$ & $-1.866$ & $-3.046$ & $-1.055$ & $-3.322$ \\
& 1-km route
& $-3.675$ & $-1.980$ & $-3.084$ & $-2.284$ & $-3.269$ \\

RSRP drop (pp)
& 1-km grid
& $-0.869$ & $-1.431$ & $-1.760$ & $-1.126$ & $-0.946$ \\
& 1-km route
& $-1.249$ & $-2.214$ & $-2.455$ & $-1.524$ & $-1.528$ \\

Radio-report outage (onsets per 1000 radio s)
& 1-km grid
& $+0.241$ & $+0.355$ & $+0.267$ & $+0.316$ & $+0.241$ \\
& 1-km route
& $+0.286$ & $+0.433$ & $+0.297$ & $+0.395$ & $+0.356$ \\

Cell diversity (distinct cells)
& 1-km grid
& $+0.298$ & $+0.574$ & $+0.131$ & $+0.303$ & $+0.192$ \\
& 1-km route
& $-0.029$ & $+0.371$ & $-0.048$ & $+0.028$ & $-0.033$ \\
\hline
\end{tabular}
\end{table*}

\begin{table}[!htbp]
\centering
\caption{B--C serving-cell sharing (\%) in \texttt{q995} and remaining segments.}
\label{tab:spatial_sharing}
\scriptsize
\setlength{\tabcolsep}{4pt}
\begin{tabular}{lcccc}
\hline
&
\multicolumn{2}{c}{1-km grid} &
\multicolumn{2}{c}{1-km route segments} \\
\cline{2-3} \cline{4-5}
Service &
\texttt{q995} &
Remaining &
\texttt{q995} &
Remaining \\
\hline
Position & 55 & 29 & 57 & 28 \\
MA       & 55 & 32 & 56 & 31 \\
TCP      & 71 & 28 & 72 & 26 \\
HTTP     & 65 & 29 & 65 & 27 \\
DNS      & 68 & 27 & 69 & 26 \\
\hline
\end{tabular}
\end{table}

\begin{table}[!htbp]
\centering
\caption{Mean train speed (km/h) in \texttt{q995} and remaining segments.}
\label{tab:spatial_speed}
\scriptsize
\setlength{\tabcolsep}{4pt}
\begin{tabular}{lcccc}
\hline
&
\multicolumn{2}{c}{1-km grid} &
\multicolumn{2}{c}{1-km route segments} \\
\cline{2-3} \cline{4-5}
Service &
\texttt{q995} &
Remaining &
\texttt{q995} &
Remaining \\
\hline
Position & 82 & 102 & 80 & 100 \\
MA       & 71 & 100 & 67 & 99 \\
TCP      & 80 & 103 & 80 & 101 \\
HTTP     & 83 & 102 & 83 & 100 \\
DNS      & 81 & 103 & 81 & 100 \\
\hline
\end{tabular}
\end{table}

Across all five services, B--C serving-cell sharing is consistently higher in \texttt{q995} segments under both spatial representations (Table~\ref{tab:spatial_sharing}). As shown in Table~\ref{tab:spatial_speed}, mean train speed is also lower in \texttt{q995} segments under both spatial representations. Slower travel increases the time spent in a segment and the number of opportunities to observe a high delay. These comparisons describe the sampled segments and cannot isolate a speed effect.

\subsection{Delay by Number of Acceptable Operators}
\label{subsec:delay_by_availability}

Table~\ref{tab:delay_by_state} compares the mean delay and the p99-tail share for each service according to the number of acceptable operators. Mean delay changes little as long as at least one operator is acceptable. The main increase occurs when no operator is acceptable. For MA Request in this state, a small number of long delays raise the mean above the median.

The upper delay tail shows the same pattern more clearly. With two or three acceptable operators, 0.56--0.83\% of the samples meet or exceed the service-specific 99th percentile. This fraction increases to 1.47--1.77\% with one acceptable operator and to 2.23--4.53\% when none is acceptable.

\begin{table}[!htbp]
\centering
\caption{Mean delay (ms) and percentage at or above the service-specific 99th percentile by number of acceptable operators. For MA Request with none acceptable, the median is 92.6~ms and the maximum is 6\,029~ms.}
\label{tab:delay_by_state}
\footnotesize
\setlength{\tabcolsep}{3pt}
\begin{tabular*}{\columnwidth}{@{\extracolsep{\fill}}lrrrr@{}}
\toprule
Acceptable operators & 3 & 2 & 1 & 0 \\
\midrule
\multicolumn{5}{l}{\textit{Mean delay (ms)}}\\
Position Report & 67.0 & 65.9 & 66.9 & 73.1\\
MA Request & 89.7 & 88.5 & 90.0 & 104.7\\
TCP & 36.6 & 35.8 & 36.8 & 41.9\\
HTTP & 80.6 & 78.9 & 82.9 & 93.3\\
DNS & 42.7 & 41.9 & 43.4 & 48.8\\
\midrule
\multicolumn{5}{l}{\textit{Transactions at or above the 99th percentile (\%)}}\\
Position Report & 0.72 & 0.81 & 1.49 & 2.23 \\
MA Request & 0.72 & 0.66 & 1.50 & 2.46 \\
TCP & 0.81 & 0.62 & 1.75 & 2.52 \\
HTTP & 0.56 & 0.83 & 1.77 & 4.53 \\
DNS & 0.78 & 0.82 & 1.47 & 3.13 \\
\bottomrule
\end{tabular*}
\end{table}

\subsection{Statistical Dependence Between Operators and Redundancy Gain}
\label{subsec:operator_dependence}

Table~\ref{tab:common_cause} summarizes the pooled and geographically conditioned operator dependence and redundancy results for both datasets. All three operators were simultaneously unacceptable in 2.41\% of valid seconds on the PR route with supplementary BQ measurements and 2.50\% across the complete measurement campaign. The corresponding estimates under independence were 0.47\% and 0.50\%. Thus, simultaneous unacceptable conditions occur approximately five times as often as expected under statistical independence. The pairwise ratios are highest for Operators B and C in both datasets, at 2.30 [2.12, 2.48] and 2.18 [2.06, 2.31], respectively.

\begin{table}[!htbp]
\centering
\caption{Statistical dependence and redundancy using
PR and BQ radio measurements. Values in brackets denote
95\% block-bootstrap confidence intervals.}
\label{tab:common_cause}
\scriptsize
\setlength{\tabcolsep}{3pt}
\begin{tabular}{@{}lcc@{}}
\hline
Metric & \shortstack{PR + BQ\\(PR route)}
       & \shortstack{PR + BQ\\(all data)}\\
\hline
Valid radio seconds & 589\,798 & 968\,882\\
\quad PR mode & 140\,400 & 140\,400\\
\quad BQ mode & 449\,398 & 828\,482\\
Operator A unacceptable (\%) & 20.6 [19.3, 21.8] & 20.2 [19.3, 21.1]\\
Operator B unacceptable (\%) & 12.8 [11.8, 13.7] & 13.5 [12.8, 14.3]\\
Operator C unacceptable (\%) & 17.9 [16.8, 19.2] & 18.1 [17.2, 19.1]\\
None acceptable, observed (\%) & 2.41 [2.02, 2.88] & 2.50 [2.21, 2.83]\\
None acceptable, independent (\%) & 0.47 [0.41, 0.54] & 0.50 [0.44, 0.55]\\
\hline
CCR (all three) & 5.13 [4.42, 5.87] & 5.03 [4.55, 5.55]\\
CCR (A--B) & 1.65 [1.51, 1.80] & 1.74 [1.64, 1.84]\\
CCR (A--C) & 1.46 [1.35, 1.57] & 1.50 [1.42, 1.58]\\
CCR (B--C) & 2.30 [2.12, 2.48] & 2.18 [2.06, 2.31]\\
\hline
Pooled CCR (2-km subset) & 5.13 & 5.13\\
Local CCR (2 km)  & 1.39 [1.23, 1.57] & 1.40 [1.29, 1.51]\\
Pooled CCR (5-km subset) & 5.13 & 5.06\\
Local CCR (5 km)  & 1.66 [1.43, 1.89] & 1.70 [1.53, 1.90]\\
Pooled CCR (10-km subset) & 5.13 & 5.04\\
Local CCR (10 km) & 1.94 [1.65, 2.27] & 2.08 [1.85, 2.34]\\
\hline
Observed redundancy gain & 5.29 [4.56, 6.15] & 5.42 [4.88, 5.99]\\
Independent redundancy gain & 27.11 [24.61, 29.85] & 27.27 [25.39, 29.39]\\
\hline
\end{tabular}
\end{table}

For the seconds retained at each spatial resolution, the pooled CCR ranges from 5.04 to 5.13. When the independence comparison is conditioned on location, the common-cause ratio decreases to 1.39--1.94 for the PR measurements supplemented by BQ measurements and to 1.40--2.08 for the complete measurement campaign across the three spatial resolutions (Table~\ref{tab:common_cause}). This reduction is consistent with shared geographical variation in radio quality. Simultaneous unacceptable conditions remain more frequent than expected locally, and differences between resolutions may partly reflect changes in the retained sample.

The observed co-occurrence of unacceptable radio states limits the redundancy gain relative to the independence case. For the PR measurements supplemented by BQ measurements, the unacceptable-time fraction of the best individual operator is 5.29 times the observed fraction of seconds in which all three operators are simultaneously unacceptable. The corresponding ratio for the complete measurement campaign is 5.42. Under statistical independence, these redundancy gains would be 27.11 and 27.27, respectively.

For both datasets, the common-cause ratio for all three operators and the pairwise dependence ratio for Operators B and C are higher in the East than in the West, whereas the observed redundancy gain is lower (Table~\ref{tab:regional_dependence}). The corresponding probabilities under statistical independence are calculated separately for each region. These comparisons do not establish that the higher statistical dependence in the East accounts for the higher delays observed there.

\begin{table}[!htbp]
\centering
\caption{Regional dependence and radio redundancy gain. Brackets give 95\% block-bootstrap intervals for East minus West. Differences use unrounded estimates.}
\label{tab:regional_dependence}
\footnotesize
\setlength{\tabcolsep}{2.4pt}
\begin{tabular*}{\columnwidth}{@{\extracolsep{\fill}}lccc@{}}
\toprule
Metric & East & West & Difference [95\% CI]\\
\midrule
\multicolumn{4}{l}{\textit{PR + BQ (PR route)}}\\
CCR (A--B--C) & 9.51 & 3.47 & 6.04 [4.02, 8.49]\\
CCR (B--C) & 4.86 & 1.47 & 3.39 [2.83, 4.02]\\
$G_{\mathrm{red}}$ & 3.36 & 7.79 & $-4.43$ [$-6.15$, $-2.99$]\\
\midrule
\multicolumn{4}{l}{\textit{PR + BQ (all data)}}\\
CCR (A--B--C) & 7.71 & 3.71 & 4.00 [2.84, 5.31]\\
CCR (B--C) & 3.63 & 1.51 & 2.12 [1.79, 2.46]\\
$G_{\mathrm{red}}$ & 4.15 & 6.91 & $-2.76$ [$-3.95$, $-1.76$]\\
\bottomrule
\end{tabular*}
\end{table}

\subsection{Serving-Cell Sharing Between Operators B and C}
\label{subsec:network_sharing}

The stronger pairwise statistical dependence observed between Operators B and C coincides with frequent serving-cell sharing. B--C sharing is observed in 20.0\% of valid radio seconds for the PR measurements supplemented by BQ measurements and 22.1\% for the complete measurement campaign. In both datasets, sharing is substantially more frequent in the East than in the West, whereas sharing between the other operator pairs is rare (Table~\ref{tab:sharing_fraction}).

The B--C serving-cell sharing indicator was validated against the separately recorded LTE cell IDs. Both conditional agreement rates exceed 95\% in both datasets. Furthermore, the RSRP and RSRQ correlations between Operators B and C are substantially higher during shared-cell observations than during non-shared observations (Table~\ref{tab:sharing_validation}).

\begin{table}[!htbp]
\centering
\caption{Serving-cell sharing between operator pairs.
Values are percentages of radio seconds with valid
serving-cell information for the corresponding pair,
with 95\% block-bootstrap confidence intervals.}
\label{tab:sharing_fraction}
\footnotesize
\setlength{\tabcolsep}{3pt}
\begin{tabular}{@{}llcc@{}}
\hline
Pair & Region & \shortstack{PR + BQ\\(PR route)}
              & \shortstack{PR + BQ\\(all data)}\\
\hline
B--C & All  & 20.0 [17.7, 22.1] & 22.1 [20.3, 23.9]\\
     & East & 42.0 [37.4, 46.3] & 39.3 [36.1, 42.4]\\
     & West & 6.5 [4.8, 8.3]    & 8.6 [7.0, 10.3]\\
A--B & All  & 0.28 [0.09, 0.57] & 0.24 [0.11, 0.42]\\
A--C & All  & 0.06 [0.01, 0.15] & 0.09 [0.03, 0.16]\\
\hline
\end{tabular}
\end{table}

\begin{table}[!htbp]
\centering
\caption{Validation of the B--C serving-cell sharing
indicator. Conditional agreement is evaluated for
observations with both LTE cell IDs recorded.}
\label{tab:sharing_validation}
\footnotesize
\setlength{\tabcolsep}{3pt}
\begin{tabular}{@{}lcc@{}}
\hline
Metric & \shortstack{PR + BQ\\(PR route)}
       & \shortstack{PR + BQ\\(all data)}\\
\hline
Cell ID match given sharing (\%) & 98.7 & 98.0\\
Sharing given cell ID match (\%) & 95.1 & 96.6\\
RSRP correlation (shared)       & 0.98 & 0.97\\
RSRP correlation (non-shared)   & 0.51 & 0.50\\
RSRQ correlation (shared)       & 0.82 & 0.80\\
RSRQ correlation (non-shared)   & 0.27 & 0.24\\
\hline
\end{tabular}
\end{table}

Table~\ref{tab:sharing_rr} presents the unadjusted and geographically adjusted risk ratios for both datasets. Before geographical adjustment, the risk ratios range from 2.28 to 3.55 for simultaneous unacceptability of all three operators and from 1.66 to 2.23 for simultaneous unacceptability of Operators B and C. After geographical adjustment, all point estimates fall below one, with several confidence intervals also entirely below one. However, the adjusted comparisons are restricted to spatial cells containing both shared and non-shared observations, and therefore represent a subset of the original measurements.

\begin{table}[!htbp]
\centering
\caption{B--C sharing risk ratios before and after
geographical adjustment. Compared seconds indicate the
percentage of eligible radio seconds within spatial cells
containing both sharing states. Brackets denote 95\%
block-bootstrap confidence intervals.}
\label{tab:sharing_rr}
\scriptsize
\setlength{\tabcolsep}{3pt}
\begin{tabular}{@{}lccc@{}}
\hline
Adjustment & \shortstack{None\\acceptable}
           & \shortstack{B--C both\\unacceptable}
           & \shortstack{Compared\\seconds (\%)}\\
\hline
\multicolumn{4}{l}{\textit{PR + BQ (PR route)}}\\
Unadjusted & 3.55 [2.61, 4.73] & 2.23 [1.73, 2.86] & --\\
2 km       & 0.78 [0.64, 0.93] & 0.87 [0.74, 0.98] & 31.2\\
5 km       & 0.68 [0.57, 0.80] & 0.84 [0.71, 0.97] & 34.6\\
10 km      & 0.80 [0.57, 1.07] & 0.82 [0.68, 0.96] & 37.8\\
\hline
\multicolumn{4}{l}{\textit{PR + BQ (all data)}}\\
Unadjusted & 2.28 [1.80, 2.83] & 1.66 [1.36, 2.01] & --\\
2 km       & 0.85 [0.72, 0.97] & 0.91 [0.80, 1.00] & 28.9\\
5 km       & 0.78 [0.65, 0.92] & 0.93 [0.80, 1.07] & 33.7\\
10 km      & 0.87 [0.65, 1.10] & 0.95 [0.79, 1.11] & 37.4\\
\hline
\end{tabular}
\end{table}

A similar reduction after geographical adjustment is observed for the upper delay tail in the PR measurements. Before adjustment, the risk ratios for a \texttt{q995} observation during B--C sharing range from 1.62 to 3.69 across the five services. After adjustment using 2-, 5-, and 10-km spatial cells, the corresponding ratios range from 0.53 to 1.08. All adjusted 95\% block-bootstrap confidence intervals include one, except for HTTP at the 10-km resolution, where the interval lies below one (Table~\ref{tab:sharing_delay_rr}). The confidence intervals are particularly wide for MA Request. The negative associations observed after adjustment should not be interpreted as evidence that serving-cell sharing improves radio or delay performance.

\begin{table}[!htbp]
\centering
\caption{B--C sharing risk ratios for \texttt{q995} delay
observations in PR mode before and after geographical adjustment.
Brackets denote 95\% block-bootstrap confidence intervals.
Compared (\%) indicates the percentage of eligible observations
within spatial cells containing both sharing states. Unadjusted estimates use all eligible observations.}
\label{tab:sharing_delay_rr}
\footnotesize
\setlength{\tabcolsep}{3pt}
\begin{tabular*}{\columnwidth}{@{\extracolsep{\fill}}lccr@{}}
\toprule
Service & Adjustment & RR [95\% CI] & Compared (\%)\\
\midrule
Position & None & 1.62 [0.98, 3.12] & --\\
 & 2 km & 0.90 [0.62, 1.56] & 33.2\\
 & 5 km & 0.98 [0.59, 1.70] & 41.5\\
 & 10 km & 0.56 [0.37, 1.33] & 46.0\\
\midrule
MA & None & 2.04 [1.08, 4.52] & --\\
 & 2 km & 1.08 [0.29, 15.02] & 28.3\\
 & 5 km & 0.79 [0.20, 5.01] & 38.4\\
 & 10 km & 0.71 [0.30, 2.50] & 44.5\\
\midrule
TCP & None & 2.82 [1.71, 5.70] & --\\
 & 2 km & 1.05 [0.76, 1.59] & 31.0\\
 & 5 km & 1.02 [0.72, 1.52] & 40.3\\
 & 10 km & 0.85 [0.66, 1.30] & 44.0\\
\midrule
HTTP & None & 2.38 [1.53, 4.16] & --\\
 & 2 km & 0.74 [0.57, 1.23] & 33.3\\
 & 5 km & 0.67 [0.43, 1.14] & 41.5\\
 & 10 km & 0.53 [0.39, 0.83] & 45.9\\
\midrule
DNS & None & 3.69 [2.60, 5.34] & --\\
 & 2 km & 0.98 [0.77, 1.41] & 31.6\\
 & 5 km & 0.90 [0.64, 1.22] & 41.9\\
 & 10 km & 0.82 [0.64, 1.10] & 46.7\\
\bottomrule
\end{tabular*}
\end{table}

\subsection{Regional Serving-Site Density and Delay}
\label{subsec:east_west}

Tables~\ref{tab:east_west_sites} and~\ref{tab:east_west_sites_full} compare the mean number of distinct serving sites observed in approximately 10-km travel segments for both datasets. The observed serving-site density is lower in the East for all three operators in both datasets. All corresponding 95\% confidence intervals for the East/West ratios remain below one.

\begin{table}[!htbp]
\centering
\caption{Observed serving-site density for PR measurements
supplemented by BQ measurements along the same route
(sites per approximately 10~km travelled).}
\label{tab:east_west_sites}
\small
\setlength{\tabcolsep}{4pt}
\renewcommand{\arraystretch}{1.1}
\begin{tabular*}{\columnwidth}{@{\extracolsep{\fill}}lccc@{}}
\hline
Operator & East & West & East/West [95\% CI] \\
\hline
A & 4.57 & 7.96 & 0.574 [0.524, 0.628] \\
B & 4.15 & 7.50 & 0.553 [0.503, 0.605] \\
C & 4.10 & 7.03 & 0.583 [0.528, 0.640] \\
\hline
\end{tabular*}
\end{table}

\begin{table}[!htbp]
\centering
\caption{Observed serving-site density across the complete measurement campaign
(sites per approximately 10~km travelled).}
\label{tab:east_west_sites_full}
\small
\setlength{\tabcolsep}{4pt}
\renewcommand{\arraystretch}{1.1}
\begin{tabular*}{\columnwidth}{@{\extracolsep{\fill}}lccc@{}}
\hline
Operator & East & West & East/West [95\% CI] \\
\hline
A & 4.97 & 7.22 & 0.688 [0.640, 0.739] \\
B & 4.70 & 6.90 & 0.681 [0.630, 0.729] \\
C & 4.52 & 6.38 & 0.708 [0.656, 0.767] \\
\hline
\end{tabular*}
\end{table}

The regional delay difference was also examined using the PR measurements after excluding observations in which no operator met the acceptable radio-condition criterion. As shown in Table~\ref{tab:east_west_delay}, the East--West mean delay differences remain positive for all five services, ranging from 6.2 to 13.4~ms, with all corresponding confidence intervals excluding zero.

\begin{table}[!htbp]
\centering
\caption{East--West mean delay differences in PR mode (ms).
Brackets denote 95\% block-bootstrap confidence intervals.}
\label{tab:east_west_delay}
\footnotesize
\setlength{\tabcolsep}{4pt}
\begin{tabular}{lcc}
\hline
Service & All observations & $\geq 1$ acceptable\\
\hline
Position & 7.0 [5.6, 8.4]   & 7.0 [5.7, 8.3]\\
MA       & 8.4 [5.4, 13.3]  & 6.5 [5.2, 7.8]\\
TCP      & 7.2 [6.1, 8.2]   & 7.1 [6.0, 8.1]\\
HTTP     & 13.7 [10.8, 16.6] & 13.4 [11.0, 15.9]\\
DNS      & 6.0 [4.7, 7.3]   & 6.2 [5.0, 7.3]\\
\hline
\end{tabular}
\end{table}

These findings indicate that the regional delay difference is not confined to periods in which all three operators simultaneously fail to meet the radio-quality criterion. Only two PR days covered both regions (Table~\ref{tab:ml_day_distribution}). The pooled comparison cannot separate location from day-to-day variation or establish that lower serving-site density or higher operator dependence caused the delay difference.

\subsection{Consistency of Radio Conditions Across Measurement Modes}
\label{subsec:bq_replication}

To examine the influence of geographical sampling on differences between the two measurement modes, PR and BQ radio measurements were compared within their common spatial cells before and after applying equal spatial weighting.

\begin{table}[!htbp]
\centering
\caption{Pooled and place-weighted radio statistics for PR
and BQ measurements along their common route.
Brackets denote 95\% block-bootstrap confidence intervals
for the pooled estimates.}
\label{tab:pr_bq_weighted}
\footnotesize
\setlength{\tabcolsep}{3pt}
\begin{tabular}{lcc}
\hline
Mode & B--C sharing (\%) & None acceptable (\%)\\
\hline
\multicolumn{3}{l}{\textit{Pooled measurements}}\\
PR & 36.67 [31.17, 42.01] & 4.06 [3.10, 5.26]\\
BQ & 14.63 [12.17, 17.00] & 1.76 [1.37, 2.22]\\
\hline
\multicolumn{3}{l}{\textit{Equal spatial weighting}}\\
PR & 32.40 & 4.51\\
BQ & 36.46 & 3.81\\
\hline
\end{tabular}
\end{table}

As shown in Table~\ref{tab:pr_bq_weighted}, the differences in B--C sharing and simultaneous radio unacceptability become smaller after equal spatial weighting. The ordering of the B--C sharing fractions also reverses. These results indicate that geographical sampling contributes to the differences observed between PR and BQ measurements. Combining the radio records assumes that the measurements are comparable across modes. Equal weighting alone cannot verify that assumption.

\begin{figure*}[!t]
    \centering
    \includegraphics[trim=0 6bp 0 5bp,clip,width=\textwidth]{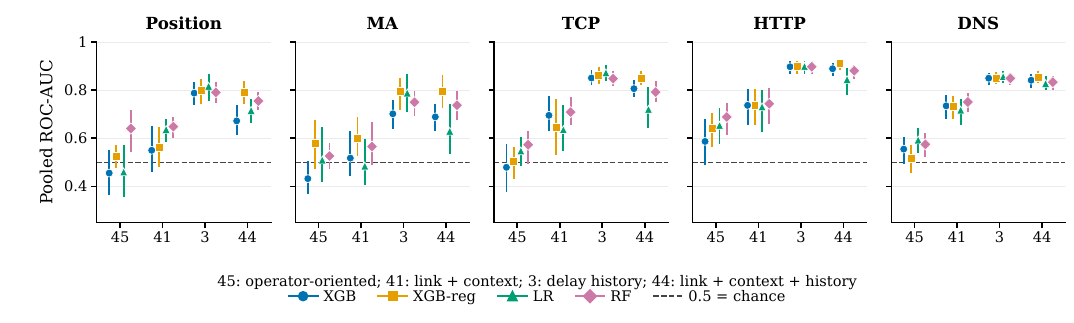}
    \caption{Pooled LODO ROC--AUC for \texttt{q995}. Bars show 95\% block-bootstrap intervals. The dashed line marks 0.5.}
    \label{fig:ml2_auc}
\end{figure*}

\subsection{Machine-Learning Assessment of High-Delay Observations}
\label{subsec:ml_results}

\subsubsection{Distribution of High-Delay Labels Across Days}

The \texttt{q995} observations are strongly concentrated on June~28--29, 2022, which account for 77--93\% of the high-delay observations within each service. The service-specific median delays on these days are 8.0--18.1~ms higher than on the other three days. Since the \texttt{q995} threshold is calculated separately for each service across all five days, the target reflects both differences in the prevailing delay level and short-lived delay excursions.

The measurements covered different parts of the railway route on different days. Consequently, leave-one-day-out (LODO) validation assesses generalization across both measurement days and, to a substantial extent, geographical regions. These temporal and geographical patterns are summarized in Table~\ref{tab:ml_day_distribution}.

\begin{table}[!htbp]
\centering
\caption{High-delay concentration and route coverage in PR mode. The \texttt{q995} column gives the share of each service's tail observations recorded on 28--29 June. Median shift is the median on 28--29 June minus that on the other three days.}
\label{tab:ml_day_distribution}
\footnotesize
\begin{tabular}{lcc}
\toprule
\multicolumn{3}{l}{\textit{High-delay observations on June 28--29}}\\
Service & \texttt{q995} (\%) & Median shift (ms)\\
\midrule
Position Report & 84 & 9.9\\
MA Request      & 77 & 9.8\\
TCP             & 93 & 8.6\\
HTTP            & 91 & 18.1\\
DNS             & 89 & 8.0\\
\midrule
\multicolumn{3}{l}{\textit{Daily positioning coverage}}\\
Day & Valid seconds & East (\%)\\
\midrule
June 27 & 24\,085 & 84\\
June 28 & 31\,309 & 100\\
June 29 & 29\,195 & 66\\
June 30 & 31\,900 & 0\\
July 1  & 25\,066 & 0\\
\bottomrule
\end{tabular}
\end{table}

\subsubsection{Discrimination Across Feature Representations}

For the \texttt{q995} target, the 45 operator-oriented features provide limited discrimination under LODO validation, with pooled ROC--AUC values of 0.43--0.69 across the four classifiers and five services (Fig.~\ref{fig:ml2_auc}). For example, the original XGBoost achieves 0.46 [0.37, 0.55] for Position Report.

Estimating the speed threshold using only the training days of each LODO fold changes the pooled ROC--AUC by less than 0.01 across all 20 service--classifier combinations for the 45-feature representation (Table~\ref{tab:ml_speed_sensitivity}).

\begin{table}[!htbp]
\centering
\caption{Sensitivity of pooled LODO ROC--AUC to
training-fold speed threshold estimation for the
45-feature representation. Values indicate the
maximum absolute AUC difference across the four
classifiers for each service.}
\label{tab:ml_speed_sensitivity}
\footnotesize
\begin{tabular}{lc}
\toprule
Service & Maximum $|\Delta\mathrm{AUC}|$\\
\midrule
Position Report & 0.0091\\
MA Request      & 0.0085\\
TCP             & 0.0028\\
HTTP            & 0.0024\\
DNS             & 0.0063\\
\bottomrule
\end{tabular}
\end{table}

The 41 link-and-context features provide higher pooled AUCs than the 45 operator-oriented features in 19 of the 20 service--classifier combinations. With regularized XGBoost, the link-and-context AUC is 0.56 [0.49, 0.64] for Position Report and 0.74 [0.66, 0.80] for HTTP. For this classifier, the 95\% confidence intervals exclude 0.5 for MA Request, TCP, HTTP, and DNS, but not for Position Report.

\begin{figure*}[!t]
    \centering
    \includegraphics[trim=0 6bp 0 5bp,clip,width=\textwidth]{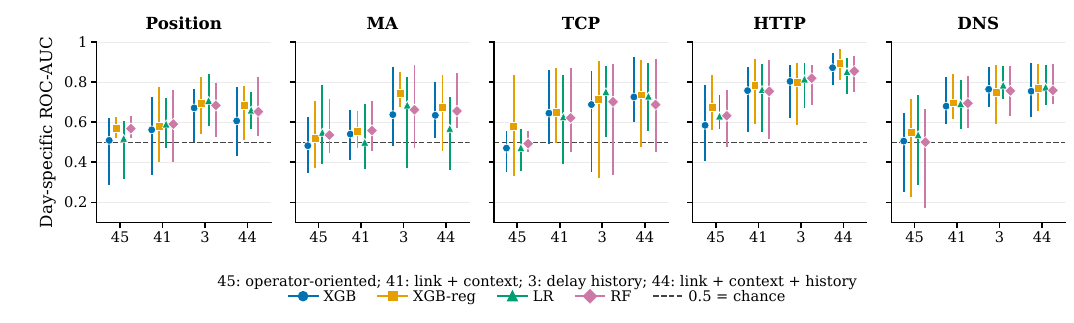}
    \caption{Mean ROC--AUC across the five held-out days for \texttt{q995}. Bars show the daily minimum and maximum. The dashed line marks 0.5.}
    \label{fig:ml2_days}
\end{figure*}

The three preceding-delay features provide stronger discrimination for \texttt{q995}, with pooled AUCs of 0.70--0.90 across classifiers and services. With regularized XGBoost, HTTP reaches 0.90 [0.87, 0.92] and TCP reaches 0.86 [0.83, 0.89]. Adding the 41 link-and-context features to delay history changes the pooled AUC by less than 0.013 for this classifier across the five services. The day-to-day variability is illustrated in Fig.~\ref{fig:ml2_days}.

\begin{figure*}[!t]
    \centering
    \includegraphics[trim=0 6bp 0 5bp,clip,width=\textwidth]{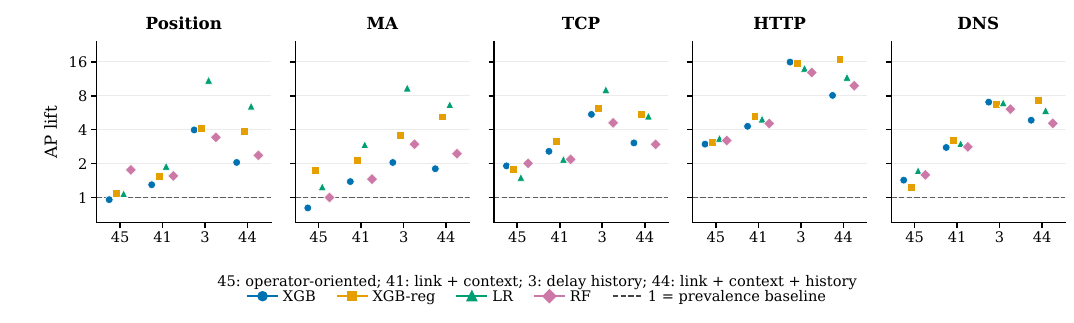}
    \caption{AP lift for \texttt{q995} under LODO validation, on a logarithmic scale. The dashed line marks the prevalence baseline. No intervals were estimated for AP.}
    \label{fig:ml2_ap}
\end{figure*}

Average precision (AP) supports the same general feature-ranking pattern (Fig.~\ref{fig:ml2_ap}). For the \texttt{q995} target, the positive-class prevalence is approximately 0.005. For HTTP with regularized XGBoost, AP lift increases from 3.1 using the 45 operator-oriented features to 5.2 using link and context, 15.6 using delay history, and 16.8 using their combination. Although the history-based representations provide higher AP lift, the absolute AP values remain low.

The four model configurations were not tuned against each other, and no paired statistical comparison was performed. Therefore, the results characterize the evaluated feature representations and model configurations without establishing the superiority of a particular classifier.

\subsubsection{Temporal Dependence and Validation Sensitivity}

\begin{figure*}[!tp]
    \centering
    \includegraphics[trim=0 6bp 0 5bp,clip,width=\textwidth]
    {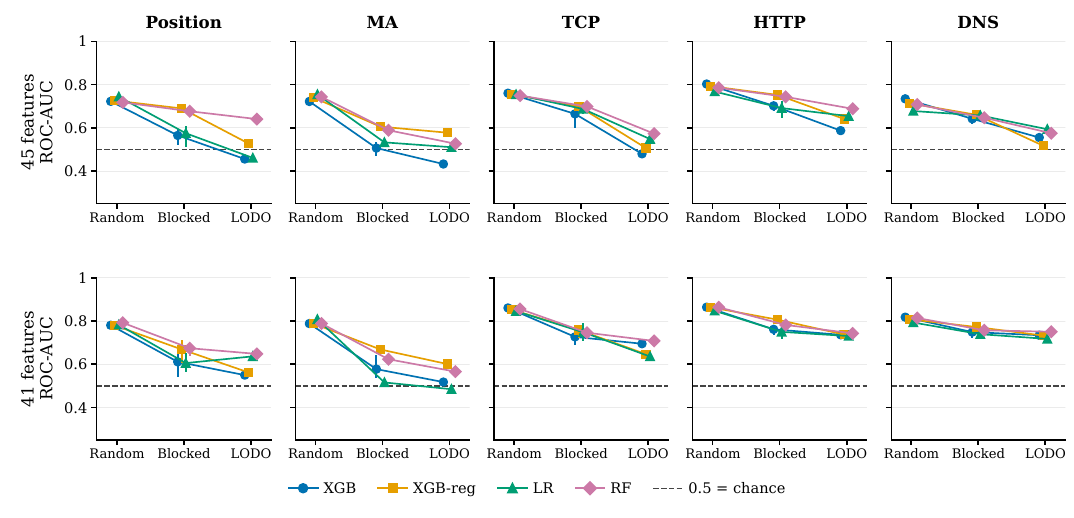}
    \caption{ROC--AUC for the 45 operator-oriented and 41 link-and-context features. Blocked results show the mean and range over three assignments.}
    \label{fig:ml2_splits_radio}
\end{figure*}

\begin{figure*}[!tp]
    \centering
    \includegraphics[width=\textwidth]
    {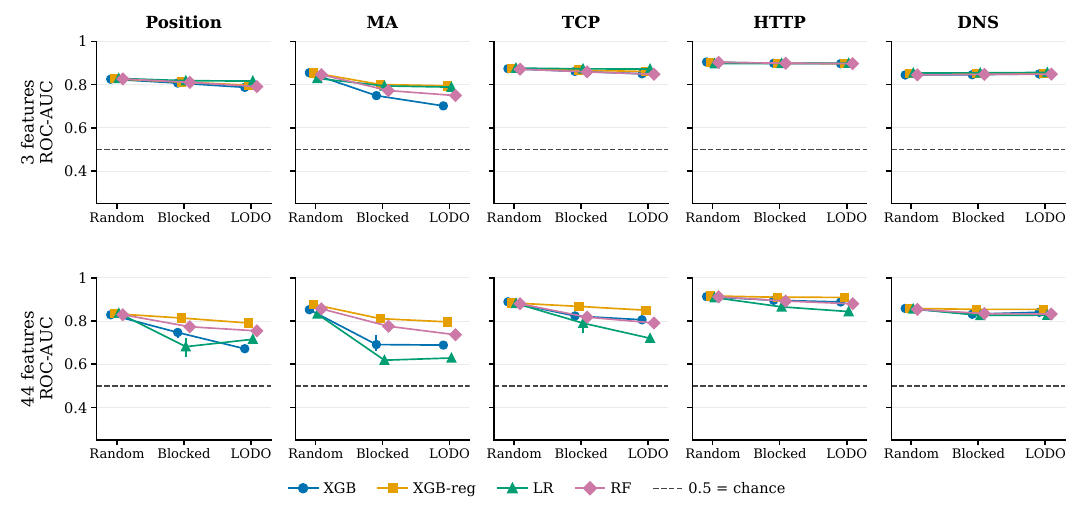}
    \caption{ROC--AUC for the three delay-history features and the 44-feature combination. Blocked results show the mean and range over three assignments.}
    \label{fig:ml2_splits_history}
\end{figure*}

The validation design substantially affects the measured \texttt{q995} discrimination (Fig.~\ref{fig:ml2_splits_radio}). For Position Report with the original XGBoost and the 45 operator-oriented features, ROC--AUC decreases from 0.72 under a stratified random row split to 0.56 under temporally blocked cross-validation and 0.46 under LODO validation. Random splitting can place temporally adjacent observations in both training and testing sets, whereas blocked evaluation excludes nearby training observations. LODO additionally changes the measurement day and geographical coverage, so these differences should not be attributed to temporal leakage alone. The corresponding results for the two history-based feature representations are shown in Fig.~\ref{fig:ml2_splits_history}.

\begin{figure*}[!tp]
    \centering
    \includegraphics[width=\textwidth]
    {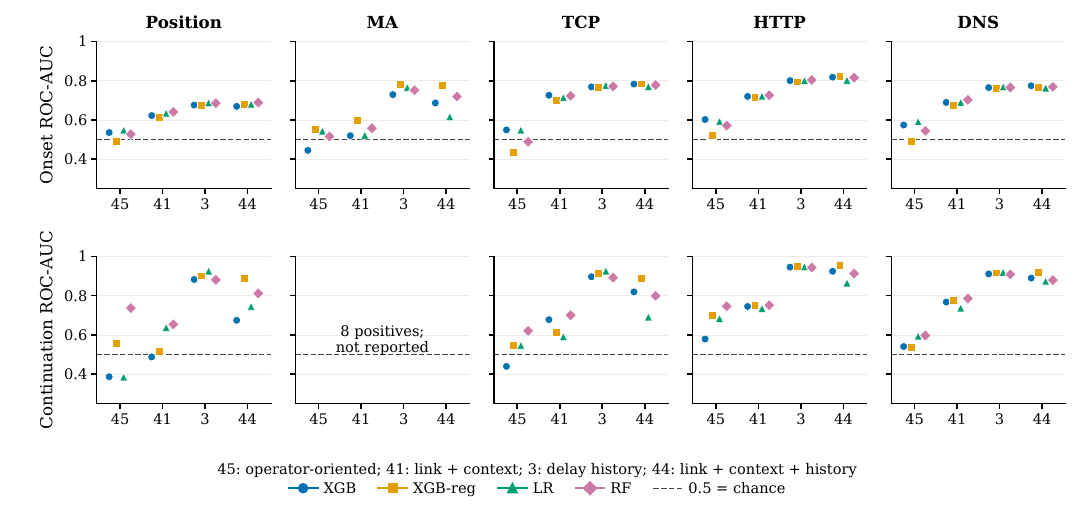}
    \caption{LODO ROC--AUC for \texttt{q995} onsets and continuations against the same negatives. MA Request has only eight continuations, so its continuation estimates are omitted.}
    \label{fig:ml2_onset_continuation_q995}
\end{figure*}

\begin{figure*}[!tp]
    \centering
    \includegraphics[width=\textwidth]
    {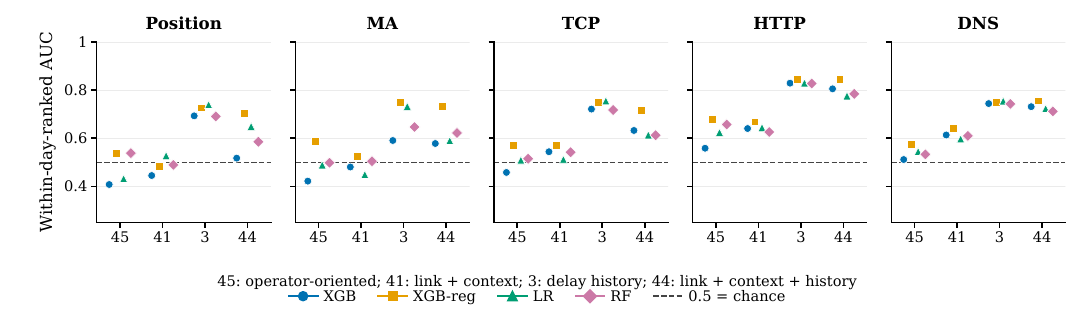}
    \caption{Pooled LODO ROC--AUC before and after within-day ranking of held-out scores. Ranks are used only for retrospective analysis.}
    \label{fig:ml2_within_day}
\end{figure*}

Delay-history discrimination is also associated with persistence of elevated delays (Fig.~\ref{fig:ml2_onset_continuation_q995}). With regularized XGBoost and delay history, ROC--AUC is higher for continuations than for onsets in all four services with sufficient continuations. For MA Request, continuation ROC--AUC is not reported because only eight positive continuation observations were available. Moreover, ranking the held-out scores within each day reduces the pooled HTTP history-only AUC from 0.90 to 0.84 and the TCP value from 0.86 to 0.75 (Fig.~\ref{fig:ml2_within_day}). These results indicate that temporal continuation and between-day score differences both contribute to pooled ranking performance.

\section{Conclusion}
\label{sec:conclusion}

This study investigated rare high-delay events in Finnish railway communications using multi-operator packet replication. Among 547\,020 successful delay observations across five services, only 21 met or exceeded the operational latency thresholds. These observations were concentrated in three temporal clusters. Eighteen of the 20 observations with complete radio measurements coincided with unacceptable radio conditions across all three operators. Under this condition, the probability of observing a delay in the highest 0.5\% of its service-specific distribution was 2.9--6.2 times the overall probability. This association persisted even under the least favorable assignment of missing radio states. Inferred serving-cell transitions and short-term RSRP drops showed no consistent positive association with the delay tail.

Simultaneous unacceptable radio conditions occurred 5.03--5.13 times as often as expected under statistical independence across the two radio datasets. Relative to the best individual operator, the observed redundancy gains were 5.29--5.42, compared with 27.11--27.27 under statistical independence. Geographical conditioning substantially reduced the estimated dependence and the association between serving-cell sharing and high delays. In both radio datasets, the common-cause ratio was higher and the observed redundancy gain and serving-site density were lower in the East than in the West. Mean PR delays were also higher in the East for all five services. The data cannot establish a causal link between these regional differences.

The machine-learning evaluation demonstrated limited discrimination using operator-oriented radio features. Link-and-context features generally improved discrimination, while preceding-delay features achieved higher pooled ROC--AUC values, partly reflecting temporal persistence and between-day differences. The variation across validation protocols highlights the sensitivity of performance estimates to temporal and geographical dependencies. The results concern identification of current high delay and do not establish advance warning performance.

The generalizability of these findings is limited by the five-day PR measurement period, the small number of operational delay events, and the concentration of 77--93\% of service-specific \texttt{q995} observations on two measurement days. The campaign used priority subscriptions, which limits extrapolation to ordinary mobile subscriptions. Furthermore, the approximately 5-s radio KPI update interval, incomplete radio measurements, and the absence of signaling-level handover logs limit the characterization of short-lived radio fluctuations and mobility events. Further measurements with repeated geographical coverage and higher-resolution network observations are needed to better understand the mechanisms underlying rare high-delay events.

Overall, the findings highlight that the benefits of multi-operator packet replication depend on the number of available connections and on their radio and geographical diversity.

\section*{Acknowledgment}
The dataset used in this study was provided through the Digirail project.

{\footnotesize
\balance
\bibliographystyle{unsrtnat}
\bibliography{bib/references}
}

\end{document}